\documentclass[preprint,12pt,nopreprintline]{elsarticle}

\usepackage{amssymb}
\usepackage{dsfont}
\usepackage{amsmath}
\usepackage{bm}
\usepackage{cleveref}
\usepackage{braket}
\usepackage{quantikz}
\usepackage{tabularx}
\usepackage{booktabs}
\usepackage{pgfplots}
\usepackage{xcolor}
\usepackage{gensymb}

\definecolor{colour1}{HTML}{045275}
\definecolor{colour2}{HTML}{089099}
\definecolor{colour3}{HTML}{7CCBA2}
\definecolor{colour4}{HTML}{FCDE9C}
\definecolor{colour5}{HTML}{F0746E}
\definecolor{colour6}{HTML}{DC3977}
\definecolor{colour7}{HTML}{7C1D6F}

\definecolor{cM}{RGB}{214,230,248}   
\definecolor{cR}{RGB}{252,226,206}   
\definecolor{cI}{RGB}{210,237,219}   
\definecolor{cS}{RGB}{232,232,232}   

\newif\ifmarkrev
\markrevfalse
\definecolor{revf}{RGB}{0,150,0}
\definecolor{reva}{RGB}{0,0,255}
\ifmarkrev
  \newcommand{\revf}[1]{\textcolor{revf}{#1}}
  \newcommand{\reva}[1]{\textcolor{reva}{#1}}
\else
  \newcommand{\revf}[1]{#1}
  \newcommand{\reva}[1]{#1}
\fi
\usetikzlibrary{patterns}
\usetikzlibrary{decorations.pathreplacing,backgrounds,matrix,calc}
\usepgfplotslibrary{groupplots}
\pgfplotsset{table/search path={.,graphics}}
\tikzset{
  qwire/.style={line width=0.5pt},
  qbund/.style={line width=1.1pt},
  qlink/.style={line width=0.5pt},
  qblk/.style={draw, rounded corners=1.5pt, minimum height=0.46cm, minimum width=0.5cm, inner sep=2pt, fill=#1},
  qnote/.style={font=\footnotesize, text=black!70},
  qbraceu/.style={decorate, decoration={brace, amplitude=4pt}, line width=0.5pt},
}
\newcommand{\qctrl}[1]{\fill #1 circle (1.7pt);}
\newcommand{\qoctrl}[1]{\filldraw[fill=white, line width=0.5pt] #1 circle (1.7pt);}
\newcommand{\qtarg}[1]{\filldraw[fill=white, line width=0.5pt] #1 circle (3pt);
  \draw[line width=0.5pt, shift={#1}] (-3pt,0) -- (3pt,0) (0,-3pt) -- (0,3pt);}
\newcommand{\qslash}[2]{\draw[qlink, shift={#1}] (-0.07,-0.11) -- (0.07,0.11);
  \path[shift={#1}] (0.06,0.05) node[font=\scriptsize, above] {#2};}

\tikzset{qregbox/.style={qblk=#1, minimum width=0.95cm, font=\scriptsize}}

\newcommand{\qnoteat}[2]{\node[qnote, anchor=east] at (-1.23,#1) {#2};}
\newcommand{\qbracenote}[3]{\draw[qbraceu] (-1.05,#1-0.12) -- (-1.05,#2+0.12)
  node[midway, left=5pt, qnote, align=right] {#3};}

\newcommand{\replicaregs}[3]{%
  \foreach \dy/\lab in {0/{$i_0^{#3}$}, -0.5/{$i_1^{#3}$}, -1.7/{$h_0^{#3}$}} {
    \draw[qwire] (0,{#1+\dy}) -- (#2,{#1+\dy}); \node[left] at (-0.05,{#1+\dy}) {\lab};}
  \draw[qwire] (0,{#1-1.1}) -- (#2,{#1-1.1}); \node[left] at (-0.05,{#1-1.1}) {$\bm{x}^{#3}$};
  \qslash{(0.32,{#1-1.1})}{$p$}
  \draw[qwire] (0,{#1-2.3}) -- (#2,{#1-2.3}); \node[left] at (-0.05,{#1-2.3}) {$h_{>0}^{#3}$};
  \qslash{(0.32,{#1-2.3})}{$b$}
  \qbracenote{#1-0.5}{#1}{velocity}
  \qnoteat{#1-1.1}{position}
  \qbracenote{#1-2.3}{#1-1.7}{history}
}
\newcommand{\replicaycoords}{\def\yva{0}\def\yvb{-0.5}\def\yx{-1.1}\def\yd{-1.7}\def\ydd{-2.3}}
\newcommand{\replicawiresbase}[1]{\replicaycoords\replicaregs{0}{#1}{}}

\newcommand{\ancillaregs}[3]{%
  \foreach \lab [count=\k from 0] in {#3} {
    \draw[qwire] (0,{#1-0.5*\k}) -- (#2,{#1-0.5*\k}); \node[left] at (-0.05,{#1-0.5*\k}) {$\lab$};
    \xdef\ancbottom{\k}}
  \ifnum\ancbottom=0
    \qnoteat{#1}{ancilla $|0\rangle$}
  \else
    \qbracenote{#1-0.5*\ancbottom}{#1}{ancillas\\$|0\rangle$}
  \fi
}

\newcommand{\circuitscale}{0.85}

\begin{document}

\begin{frontmatter}

\title{Mean-field quantum algorithm for the nonlinear lattice Boltzmann method}

\author[label1]{Lukas C. Birk}
\author[label1]{Josef M. Winter}
\author[label2,label3]{Felix Tennie}
\author[label4]{Daniel Berger}
\author[label1]{Nikolaus A. Adams}

\affiliation[label1]{organization={Technical University of Munich, School of Engineering and Design, Department of Engineering Physics and Computation, Chair of Aerodynamics},
            addressline={Boltzmannstr. 15}, 
            city={Garching},
            postcode={85748}, 
            state={Bavaria},
            country={Germany}}

\affiliation[label2]{organization={City St George's, University of London, Department of Engineering},
            addressline={Northampton Square}, 
            city={London},
            postcode={EC1V 0HB},
            country={United Kingdom}}

\affiliation[label3]{organization={Imperial College London, Department of Aeronautics},
            addressline={Exhibition Road}, 
            city={London},
            postcode={SW7 2BX},
            country={United Kingdom}}

\affiliation[label4]{organization={Siemens Digital Industries Software},
            addressline={Siemenspromenade 18}, 
            city={Erlangen},
            postcode={91058},
            country={Germany}}

\begin{abstract}
Quantum computers can encode a flow field on $N$ lattice nodes \revf{using only $\mathcal{O}(\log N)$ qubits.}
A promising candidate for quantum computational fluid dynamics is the lattice Boltzmann method (LBM) because of its mesoscopic formulation.
Its collision is nonlinear, whereas quantum evolution is linear.
Existing quantum LBM approaches therefore either restrict themselves to linear dynamics, such as advection-diffusion, or handle nonlinearity through truncated linearisation, intermediate measurements, or postselection.
Carleman linearisation uses an infinite hierarchy of tensor powers, which must be truncated and remains accurate only for weak nonlinearities.
Hybrid schemes require repeated measurement and re-encoding at each time step, potentially compromising the quantum advantage.
Non-unitary collision operators realised via postselection incur a loss of success probability at every step.
We present a quantum algorithm that realises the full nonlinear collision, including the quadratic incompressible and cubic weakly compressible Boltzmann-equilibrium terms, over multiple time steps within a single quantum circuit.
It builds on the mean-field embedding, which represents lattice-state dynamics through $n$ linearly evolving replicas.
Its first key element is equilibrium injection, which rotates amplitude from an equilibrium source into the stresses, controlled on the momentum state of partner replicas.
The equilibrium is thus never evaluated explicitly but arises from the control probabilities.
No information needs to be extracted between time steps, and the cost per time step grows only polylogarithmically in $N$.
\reva{Its second key element is Richardson extrapolation in the number of replicas, which largely removes the remaining finite-$n$ error.}
Gate-level simulations with up to $29$ qubits and an emulator with up to $16$ replicas confirm the algorithm's functionality for a one-dimensional benchmark.
\reva{Extensions to two and three dimensions are outlined.}
\end{abstract}


\end{frontmatter}

\section{Introduction}
\label{chap:Introduction}
Quantum computers promise exponential speedups for large problems.
The algorithm of Harrow, Hassidim and Lloyd \cite{Harrow.2009} for linear systems and that of Berry et al. \cite{Berry.2017} for linear differential equations scale polylogarithmically with problem dimension.
Nonlinear dynamics, however, cannot be mapped directly onto them, since quantum evolution is linear.
Leyton and Osborne \cite{Leyton.2008} proposed the first quantum algorithm for nonlinear differential equations.
\revf{Each integration step consumes several copies of the current state to prepare a single copy of the next state.
The number of required copies therefore grows exponentially with integration time.}
Later approaches embed the nonlinear dynamics into a larger linear system.
Liu et al. \cite{Liu.2021} used Carleman linearisation \cite{Carleman.1932}, which treats the tensor powers of the state as additional variables and truncates the resulting hierarchy.
Xue et al. \cite{Xue.2021} embedded a homotopy perturbation series into a finite linear system.
Joseph \cite{Joseph.2020} applied the Koopman\reva{--}von Neumann formulation, which evolves a wave function on the state space linearly, at the price of discretising the entire state space.\par
In fluid dynamics, the lattice Boltzmann method (LBM) provides a natural setting for quantum algorithms. 
Its dynamics consist of a global linear streaming step and a local collision step with a nonlinear equilibrium distribution.
Early quantum approaches, however, largely avoided implementing the nonlinear equilibrium directly.
Yepez \cite{Yepez.2001} introduced a quantum lattice-gas automaton, the discrete predecessor of the LBM, in which qubits encode the particle occupations of each node.
Its collision is a local unitary by construction, yet for a globally phase-coherent system the resulting mesoscopic dynamics follow a lattice Boltzmann equation with a nonlocal collision term.
Other works omitted the collision entirely and solved the collisionless Boltzmann equation, a linear transport equation.
Todorova and Steijl \cite{Todorova.2020} encoded it in a single register and applied reservoir-based time integration, reducing memory and measurement demands while still requiring multiple realisations to obtain a solution.
Schalkers and Möller \cite{Schalkers.2024b} presented an efficient algorithm whose streaming step, inspired by the Draper adder \cite{Draper.2000}, considerably reduces the number of two-qubit gates and incorporates boundary conditions via quantum specular reflection.\par
The first quantum LBM algorithms with a collision step linearised the equilibrium, so that the LBM reduces to the advection-diffusion equation.
Budinski \cite{Budinski.2021} proposed the first quantum LBM for this equation, in which the non-unitary collision is realised as a linear combination of unitaries.
Since this operation succeeds only with a certain probability, the state must be measured and reinitialised at each time step.
Wawrzyniak et al. \cite{Wawrzyniak.2025} removed this bottleneck with dynamic circuits.
Mid-circuit measurements adaptively update the quantum state, allowing the advection-diffusion equation to be solved over multiple time steps without returning to a classical computer.
For linear collisions, the time integration can thus remain on the quantum computer.\par
For the nonlinear collision, three directions have emerged.
The first is the Carleman linearisation.
Itani and Succi \cite{Itani.2022} showed that the Carleman error of the BGK collision decreases exponentially with truncation order.
However, linearising the collision sacrifices streaming accuracy and rapidly increases the number of Carleman variables required.
Sanavio and Succi \cite{Sanavio.2024} found acceptable accuracy for Kolmogorov-like flows up to a Reynolds number of $100$.
They designed an explicit circuit for one time step whose depth is independent of the number of nodes.
Jennings et al. \cite{Jennings.2026} derived fault-tolerant resource estimates for a Carleman scheme that embeds all time steps into a single linear system.
They showed that the expansion diverges beyond a threshold Reynolds number and that any quantum advantage is at most polynomial and lost for a full flow-field readout.
Yao and Succi \cite{Yao.2026} formulated the Carleman scheme in a weighted Hermite moment basis, whose block structure of conserved and relaxing modes enables a block encoding with success probability that decreases only polynomially with the number of time steps.
Several tens of time steps thus run coherently within a single circuit, although the accuracy remains limited by the truncation of the hierarchy.
The second direction replaces the BGK collision by a linear one.
Wang et al. \cite{Wang.2025} used a node-level lattice-gas ensemble, whose collision acts linearly but whose state space grows exponentially with the number of discrete velocities.
Transport and collision proceed coherently over many time steps, but an additional step is required to keep the ensemble near equilibrium.
The third direction trains a variational quantum circuit to reproduce the collision.
\reva{Itani \cite{Itani.2025} trained a generic circuit, symmetrised by an in-circuit average over transformed copies, and imposed conservation through the loss function, falling back to the classical collision below a velocity threshold.
L\u{a}c\u{a}tu\c{s} and M\"oller \cite{Lacatus.2026} built the symmetries into an equivariant ansatz that conserves mass by construction, whereas momentum enters via a penalty term.
Birk et al. \cite{Birk.2027} learned only the equilibrium with an angle-encoded circuit and imposed the relaxation exactly, which yields the full BGK collision for arbitrary relaxation parameters without retraining.
All three exchange classical data between time steps.}\par
Lloyd et al. \cite{Lloyd.2020} proposed a fundamentally different embedding, the mean-field approach for a class of nonlinear ordinary differential equations.
Instead of tracking higher tensor powers, it evolves $n$ identical replicas of the state under a linear generator.
The replicas interact weakly, and each responds to the average field of the others, analogously to Hartree theory.
The nonlinearity thus emerges from the interaction, and no hierarchy has to be truncated.
The number of replicas and the number of Euler time steps both grow only quadratically with the integration time.
Tennie et al. \cite{Tennie.2025} identified this approach as a promising route to nonlinear dynamics and turbulence on quantum computers.\par
To our knowledge, the mean-field approach has not yet been realised for LBM.
In this work, we develop a mean-field quantum algorithm for the LBM with full nonlinear collision.
This work makes three key contributions.
First, we formulate the LBM as a mean-field problem, in which each replica holds the entire lattice, and only the equilibrium computation couples the replicas.
Moment transform, relaxation and streaming act on each replica separately and follow the ideas of established constructions \cite{Khan.2026, Schalkers.2024b}.
The resulting circuit performs multiple time steps without extracting information in between, and its cost per time step grows only polylogarithmically with the number of nodes.
Second, we introduce an equilibrium injection that realises the quadratic incompressible and cubic \reva{weakly} compressible equilibria as two- and three-replica rotations.
Amplitude is rotated from an equilibrium source into the stresses, controlled on the momentum state of partner replicas, so that the equilibrium is not evaluated but arises from the control probabilities.
Third, we identify the scheme's error contributions and, to our knowledge for the first time, reduce the finite-$n$ error of a mean-field algorithm by extrapolating \revf{results obtained at different numbers of replicas $n$.}
Gate-level simulations and a symmetric-subspace emulator demonstrate the functionality on a one-dimensional benchmark.\par
\Cref{chap:Methodology} recalls the LBM and the mean-field theory, \cref{chap:algorithm} presents the circuit, \cref{chapter:Results} demonstrates its functionality, and \cref{chapter:Conclusion} concludes the paper.
\section{Methodology}
\label{chap:Methodology}
\subsection{The Lattice Boltzmann Method}
The \reva{LBM} describes fluid flow through the evolution of mesoscopic particle populations  $f_i(\bm{x}, t)$, representing the density of particles at lattice node $\bm{x}$ and time $t$ with discrete velocity $\bm{c}_i$. 
The macroscopic flow emerges from their collective evolution.
The set of admissible velocities is fixed by the chosen velocity set, commonly denoted as D$d$Q$q$ (e.g., D1Q3 or D2Q9), where $d$ is the number of spatial dimensions and $q$ the number of discrete velocities. 
A velocity set therefore defines the lattice topology and the neighbouring nodes that exchange information in one time step.
The evolution of the populations is governed by the discrete Boltzmann equation
\begin{equation} \label{eq:2.1}
    f_i (\bm{x} + \bm{c}_i \Delta t, t + \Delta t) - f_i (\bm{x}, t) = \Delta t \, \Omega_i (\bm{x}, t) \text{,}
\end{equation}
solved in two consecutive steps\reva{, in lattice units with $\Delta x = \Delta t = 1$}.
At each lattice node, the collision operator  $\Omega_i$ locally redistributes the particle populations. 
The resulting post-collision populations are then propagated along $\bm{c}_i$ to neighbouring nodes during streaming.
The exact collision operator, however, is more complex, involving a high-dimensional integral over pre- and post-collision velocities and depending nonlinearly on the distribution functions and the collision cross-section.
To simplify the collision operator, approximate models represent the collision dynamics as relaxation towards a local equilibrium $f_i^{\mathrm{eq}}$.
A second-order expansion of the Maxwell\reva{--}Boltzmann distribution in the macroscopic velocity yields the equilibrium distribution
\begin{equation} \label{eq:2.2}
    f_i^{\mathrm{eq}} = w_i \, \rho \left( 1 + \frac{\bm{c}_i \cdot \bm{u}}{c_s^2} + \frac{(\bm{c}_i \cdot \bm{u})^2}{2 c_s^4} - \frac{\bm{u} \cdot \bm{u}}{2 c_s^2} \right) \text{.}
\end{equation}
Its discrete form involves the lattice weights $w_i$ and the lattice speed of sound $c_s$, with $c_s^2 = 1/3$ in standard velocity sets.\par
The simplest of these is the Bhatnagar--Gross--Krook (BGK) model \cite{Bhatnagar.1954},
\begin{equation} \label{eq:2.3}
    \Omega_i = -\frac{1}{\tau}\left(f_i - f_i^{\mathrm{eq}}\right) \text{,}
\end{equation}
in which all populations relax to equilibrium with a single relaxation time $\tau$.
Although simple and efficient, this single parameter controls all relaxation processes simultaneously, limiting the model's stability and flexibility, as becomes apparent in moment space.\par
The population vector $\bm{f} = (f_0, f_1, \dots, f_{q-1})^{\reva{\top}}$ is mapped onto a moment vector $\bm{m} = M\bm{f}$, where the invertible transformation matrix $M$ is determined by the velocity set. 
The lowest-order moments correspond directly to macroscopic flow quantities.
The $0^{\mathrm{th}}$ and $1^{\mathrm{st}}$ moments yield the density and momentum
\begin{equation} \label{eq:2.4}
    m_0 = \rho = \sum_i f_i, \,\, \quad \,\, m_1 = \bm{j} = \rho\bm{u} = \sum_i f_i \, \bm{c}_i \text{,}
\end{equation}
while higher-order moments relate to quantities such as the stress tensor.
Analogously, the equilibrium moments are obtained as $\bm{m}^{\mathrm{eq}} = M\bm{f}^{\mathrm{eq}}$.
As all populations relax at the same rate in the BGK model, every non-conserved moment also relaxes at that rate $s = 1/\tau$, whereas mass and momentum are conserved by the collision.\par
The multiple-relaxation-time (MRT) model \cite{Lallemand.2000} generalises this by performing the collision in moment space 
\begin{equation} \label{eq:2.5}
    \bm{m}^{*} = \bm{m} - S\left(\bm{m} - \bm{m}^{\mathrm{eq}}\right) \text{,}
\end{equation}
where $\bm{m}^{*}$ is the post-collision moment vector and \revf{$S = \mathrm{diag}(s_0, \dots, s_{q-1})$} is a relaxation matrix.
Conserved moments are assigned zero relaxation rates \revf{$s_k = 0$}, whereas each non-conserved moment relaxes to equilibrium at an individually chosen rate \revf{$s_k$}.
\revf{If all non-conserved moments share the rate $s_k = s$, the MRT model reduces to the BGK model of \cref{eq:2.3}.}
The post-collision populations are recovered via $\bm{f}^{*} = M^{-1}\bm{m}^{*}$ and passed on to the streaming step.
\subsection{Mean-Field Theory}
\label{sec:mean_field}
Quantum evolution is linear, whereas the LBM collision is nonlinear through the equilibrium.
Therefore, nonlinear dynamics must be embedded in a larger, linear system.
A general nonlinear differential equation with polynomial nonlinearity has the form
\begin{equation}\label{eq:mf_problem}
    \frac{\mathrm{d}\bm{\xi}}{\mathrm{d}t} = F_1\,\bm{\xi} + F_{m}\,\bm{\xi}^{\otimes m},
\end{equation}
with a linear tensor $F_1$ and a nonlinear tensor $F_{m}$ of order $m$ operating on the $\reva{D_\xi}$-dimensional state $\bm{\xi}$.
\reva{The LBM collision of \cref{eq:2.5} is an explicit Euler step of this equation, in which the relaxation is linear in the moments and nonlinear only through its target $\bm{m}^{\mathrm{eq}}$.}
A well-known embedding is the Carleman linearisation~\cite{Carleman.1932,Liu.2021,Itani.2022}.
It treats the tensor powers $\bm{z}_k = \bm{\xi}^{\otimes k}$ as independent variables, which obey the linear but infinite-dimensional hierarchy
\begin{equation}\label{eq:carleman_hierarchy}
    \reva{\frac{\mathrm{d}\bm{z}_k}{\mathrm{d}t} = \sum_{l} A_{k,l}\,\bm{z}_l,
    \qquad
    A_{k,l} =
    \begin{cases}
        \mathcal{F}_1^{(k)}, & l = k,\\
        \mathcal{F}_m^{(k)}, & l = k+m-1,\\
        0, & \text{otherwise},
    \end{cases}}
\end{equation}
\reva{where $\mathcal{F}_1^{(k)}$ and $\mathcal{F}_m^{(k)}$ sum $F_1$ and $F_m$ over the $k$ factors of $\bm{z}_k$.} 
\reva{As each $\bm{z}_k$ couples to the higher power $\bm{z}_{k+m-1}$, the hierarchy never closes and} must be truncated at a rather low order $K$, which is accurate only for weak nonlinearities \cite{Liu.2021}.\par
\revf{The mean-field approach of Lloyd et al. \cite{Lloyd.2020} rather keeps only a single tensor power $\ket{X} = \ket{\bm{\xi}}^{\otimes n}$ of $n$ identical replicas of the normalised state $\ket{\bm{\xi}}$.
Since $\braket{\bm{\xi}|\bm{\xi}} = 1$, tracing out $n-k$ replicas leaves $(\ket{\bm{\xi}}\bra{\bm{\xi}})^{\otimes k}$, the density-matrix form of the Carleman variable $\bm{z}_k$, for any $k \le n$.
The number of replicas $n$ thereby takes the role of the Carleman truncation order $K$.
Instead of a truncation error, the mean field carries a finite-$n$ error of order $1/n$.}
For \cref{eq:mf_problem}, \revf{these replicas} evolve under the linear equation
\begin{equation} \label{eq:mf_generator}
    \frac{\mathrm{d}\ket{X}}{\mathrm{d}t} = \underbrace{\Bigl(\sum_{\reva{\gamma}} F_1^{(\reva{\gamma})} + \binom{n-1}{m-1}^{-1}\sum_{\reva{\gamma}}\;\sum_{\reva{\delta_1<\dots<\delta_{m-1}}} F_{m}^{(\reva{\gamma\leftarrow \delta_1\dots \delta_{m-1}})}\Bigr)}_{\mathcal{G}}\ket{X},
\end{equation}
\reva{where $\gamma = 1, \dots, n$ runs over all replicas and the inner sum over all groups of $m-1$ replicas $\delta_1,\dots,\delta_{m-1}$ other than $\gamma$.}
The linear part \reva{$F_1^{(\gamma)}$} acts on each replica separately, while the nonlinear part becomes an $m$-body interaction, where \reva{$F_{m}^{(\gamma\leftarrow \delta_1\dots \delta_{m-1})}$} is $F_{m}$ applied to replica \reva{$\gamma$}, conditioned on the group \reva{$\delta_1,\dots,\delta_{m-1}$}.\par
\revf{The mechanism is most transparent for a quadratic nonlinearity $m = 2$, for which each \reva{two-body term $F_2^{(\gamma\leftarrow\delta)}$} couples replica \reva{$\gamma$} to a single partner \reva{$\delta$}.
Consider one time step $\Delta t$ starting from the product state $\ket{\bm{\xi}}^{\otimes n}$.
The replicas evolve into $(\mathds{1} + \Delta t\,\mathcal{G})\ket{\bm{\xi}}^{\otimes n} + \mathcal{O}(\Delta t^2)$, and the update of \reva{a fixed} replica $\alpha$ follows by tracing out all other replicas.\footnote{The term $\mathcal{O}(\Delta t^2)$ collects the neglected higher orders of the time step, while the product state $\ket{\bm{\xi}}^{\otimes n}$ neglects the correlations that the \reva{two-body} terms of $\mathcal{G}$ left between the replicas in earlier steps, which are of order $1/n$.
The first error vanishes for $\Delta t \to 0$ and the second for $n \to \infty$.}}
\reva{Each ordered pair $(\gamma,\delta)$ in \cref{eq:mf_generator} either avoids $\alpha$, conditions on it ($\delta = \alpha$), or updates it ($\gamma = \alpha$), with the other replica of the pair denoted by $\beta$, so that $\mathcal{G}$ can be split into three groups of terms}
\begin{equation}\label{eq:mf_generator_split}
\begin{aligned}
    \mathcal{G} = {} & \underbrace{\sum_{\gamma\neq\alpha}F_1^{(\gamma)} + \frac{1}{n-1}\sum_{\gamma\neq\alpha}\;\sum_{\delta\neq\alpha,\gamma}F_2^{(\gamma\leftarrow\delta)}}_{\text{spectators}} \\
    & + \underbrace{\frac{1}{n-1}\sum_{\beta\neq\alpha}F_2^{(\beta\leftarrow\alpha)}}_{\alpha\text{ as control}}
    + \underbrace{F_1^{(\alpha)} + \frac{1}{n-1}\sum_{\beta\neq\alpha}F_2^{(\alpha\leftarrow\beta)}}_{\alpha\text{ active}}.
\end{aligned}
\end{equation}
The spectator terms act only on other replicas, so after tracing out they contribute a multiple of $\ket{\bm{\xi}}_{\alpha}$ and change at most the normalisation of the reduced state.
The control terms use $\alpha$ only to condition the update of other replicas and, by construction, leave its state unchanged.
Only the active terms update $\alpha$.
Since all partners are in $\ket{\bm{\xi}}$, tracing them out amounts to the inner product
\begin{equation}\label{eq:mf_partial_trace}
    {}_{\neq\alpha}\!\bra{\bm{\xi}}^{\otimes(n-1)}\Bigl(F_1^{(\alpha)} + \frac{1}{n-1}\sum_{\beta\neq\alpha}F_2^{(\alpha\leftarrow\beta)}\Bigr)\ket{\bm{\xi}}^{\otimes n} = F_1\bm{\xi} + F_2\,\bm{\xi}^{\otimes 2}.
\end{equation}
\reva{The $n-1$ equal partner contributions cancel the prefactor, as do the $\binom{n-1}{m-1}$ groups for general $m$.}\par 
\reva{To see why the two-body terms $F_2^{(\alpha\leftarrow\beta)}$ yield a quadratic contribution although $\alpha$ itself takes part, consider a single term that maps a state $\ket{\chi_{\mathrm{in}}}$ of $\alpha$ onto $\ket{\chi_{\mathrm{out}}}$, conditioned on $\beta$ being in a control state $\ket{\chi_{\mathrm{ctl}}}$.
Since the inner product acts only on $\beta$, it yields
\begin{equation}\label{eq:mf_interaction}
    {}_{\beta}\!\bra{\bm{\xi}}\bigl(\ket{\chi_{\mathrm{out}}}\!\bra{\chi_{\mathrm{in}}}_{\alpha} \otimes \ket{\chi_{\mathrm{ctl}}}\!\bra{\chi_{\mathrm{ctl}}}_{\beta}\bigr)\ket{\bm{\xi}}_{\alpha}\ket{\bm{\xi}}_{\beta} = \braket{\chi_{\mathrm{in}}|\bm{\xi}}\,\lvert\braket{\chi_{\mathrm{ctl}}|\bm{\xi}}\rvert^2\,\ket{\chi_{\mathrm{out}}}.
\end{equation}
Replica $\beta$ enters through the control probability $\lvert\braket{\chi_{\mathrm{ctl}}|\bm{\xi}}\rvert^2$, which is already quadratic.
The degree to which the term $\alpha$ contributes is therefore set by the amplitude $\braket{\chi_{\mathrm{in}}|\bm{\xi}}$.
If $\ket{\chi_{\mathrm{in}}}$ is a state of the flow, this amplitude adds a third factor $\bm{\xi}$, making the term cubic.
If $\ket{\chi_{\mathrm{in}}} = \ket{r}$ is instead a fixed reference state, its amplitude is constant and can be absorbed into $F_2$, so that the term is quadratic.
Lloyd et al.~\cite{Lloyd.2020} introduce such a constant component $\xi_0$ by augmenting the equation with $\mathrm{d}\xi_0/\mathrm{d}t = 0$, which their non-unitary evolution preserves.
A unitary realisation adds the reverse map $\ket{r}\!\bra{\chi_{\mathrm{out}}}$, whose cubic term affects only $\braket{r|\bm{\xi}}$ and lets it slowly drift.
In the proposed algorithm, this reference is the equilibrium source (\cref{sec:encoding}), and its drift contributes to the injection error (\cref{sec:injection}).}\par
Replica $\alpha$ therefore evolves as
\begin{equation} \label{eq:mf_reduced_step}
    \ket{\bm{\xi}}_{\alpha} \;\longmapsto\;
    \ket{\bm{\xi}}_{\alpha} + \Delta t\,\bigl(F_1\bm{\xi} + F_{m}\bm{\xi}^{\otimes m}\bigr) + \mathcal{O}\!\left(E^2\Delta t^2\right),
\end{equation}
by an explicit Euler step of \cref{eq:mf_problem}, where $E$ denotes the average magnitude of the generator $\mathcal{G}$ over the integration time \cite{Lloyd.2020}.
Each replica thus responds to the averaged field of all its partners rather than to any individual one, analogously to the effective dynamics described by the Vlasov equation or Hartree theory.\par
Like the Carleman linearisation, the mean-field approach rests on closure.
Carleman truncates higher tensor powers, whereas the mean-field approach assumes that replicas remain uncorrelated.
This corresponds to the molecular-chaos assumption of kinetic theory, which closes the BBGKY hierarchy by neglecting correlations between colliding particles.
For finite $n$, however, each interaction leaves its replicas weakly correlated.
A later interaction involving one of these replicas no longer acts on an independent copy, which is the case for a fraction $\sim m^2/n$ of all pairs of interactions.
The resulting deviation from the mean field is the finite-$n$ error.
After $T$ steps the reduced state of one replica is only approximately pure \cite{Lloyd.2020}
\begin{equation} \label{eq:mf_error}
    \sigma^{(1)}_T = \ket{\bm{\xi}_T}\bra{\bm{\xi}_T} + \mathcal{O}\!\left(E^2\,t\,\Delta t\,m^2/n\right),
\end{equation}
with $t = T\Delta t$ and $\ket{\bm{\xi}_T}$ the Euler solution.
This estimate holds for $n \gg mT$ \cite{Lloyd.2020}.
Relative to the Euler error, the finite-$n$ error is suppressed by the factor $m^2/n$.
For the LBM with $\Delta t = 1$, the update is itself the Euler step, which leaves the finite-$n$ error as the only error of the mean-field closure.
With $n \propto mT$ replicas\reva{ of $\lceil\log_2 D_\xi\rceil$ qubits each, the mean-field embedding requires $\mathcal{O}(mT\log D_\xi)$ qubits}.\par
\section{Quantum Algorithm}
\label{chap:algorithm}
\begin{figure}[htbp]
    \centering
    \resizebox{0.75\width}{!}{
\begin{tikzpicture}[x=1cm, y=1cm, font=\small,
  wire/.style={line width=0.5pt},
  blk/.style={draw, rounded corners=1.5pt, minimum height=0.52cm, minimum width=0.78cm, inner sep=1pt, fill=#1},
  link/.style={line width=0.5pt},
  brc/.style={decorate, decoration={brace, amplitude=4pt, mirror}, line width=0.5pt},
  grp/.style={decorate, decoration={brace, amplitude=3pt}, line width=0.4pt}]
  \def\ya{0}\def\yb{-0.8}\def\yn{-2.0}\def\ymid{-1.36}
  \def\xend{15.0}
  \foreach \y/\lab in {\ya/{replica 1}, \yb/{replica 2}, \yn/{replica $n$}} {
    \draw[wire] (0,\y) -- (\xend,\y);
    \node[left] at (-0.05,\y) {\lab};
    \draw[wire] (0.25,\y-0.11) -- (0.39,\y+0.11);
    \node[font=\scriptsize, above] at (0.43,\y+0.04) {$n_q$};
  }
  \newcommand{\pairgate}[4]{
    \draw[link] (#1,#2) -- (#1,#3);
    \fill (#1,#3) circle (2.2pt);
    \node[blk=cI, minimum width=0.4cm, minimum height=0.44cm, inner sep=0.5pt] at (#1,#2) {\scriptsize $#4$};}
  \newcommand{\wiredots}[3]{%
    \fill[cI!55] (#1,#3-0.05) rectangle (#2,#3+0.05);
    \foreach \d in {-0.1,0,0.1} \fill ({(#1+#2)/2+\d},#3) circle (0.7pt);}
  \newcommand{\layer}[3]{%
    \begin{scope}[on background layer]
      \fill[cI!55, rounded corners=3pt] (#1-0.3,0.88) rectangle (#1+4.3,\yn-0.4);
    \end{scope}
    \node[font=\footnotesize, above] at (#1+2.0,0.88) {#3};
    \wiredots{#1}{#1+0.8}{\ya} \pairgate{#1}{\yb}{\ya}{#2} \pairgate{#1+0.8}{\yn}{\ya}{#2}
    \wiredots{#1+1.3}{#1+2.1}{\yb} \pairgate{#1+1.3}{\ya}{\yb}{#2} \pairgate{#1+2.1}{\yn}{\yb}{#2}
    \foreach \y in {\ya,\yb,\yn} \wiredots{#1+2.35}{#1+2.95}{\y}
    \wiredots{#1+3.2}{#1+4.0}{\yn} \pairgate{#1+3.2}{\ya}{\yn}{#2} \pairgate{#1+4.0}{\yb}{\yn}{#2}
    \draw[grp] (#1-0.15,0.3) -- (#1+0.95,0.3) node[midway, above=2pt, font=\scriptsize] {$\beta=1$};
    \draw[grp] (#1+1.15,0.3) -- (#1+2.25,0.3) node[midway, above=2pt, font=\scriptsize] {$\beta=2$};
    \draw[grp] (#1+3.05,0.3) -- (#1+4.15,0.3) node[midway, above=2pt, font=\scriptsize] {$\beta=n$};}
  \foreach \y in {\ya,\yb,\yn} \node[blk=cM] at (1.25,\y) {$\hat{M}$};
  \node at (1.25,\ymid) {$\vdots$};
  \layer{2.3}{\mathcal{I}^{-}}{$\mathcal{I}^{-}$:\; $-\bm{m}^{\mathrm{eq}}(\bm{j})$}
  \foreach \y in {\ya,\yb,\yn} \node[blk=cR] at (7.3,\y) {$\mathcal{R}$};
  \node at (7.3,\ymid) {$\vdots$};
  \layer{8.3}{\mathcal{I}^{+}}{$\mathcal{I}^{+}$:\; $+\bm{m}^{\mathrm{eq}}(\bm{j})$}
  \foreach \x/\lab/\col in {13.25/{$\hat{M}^{\top}$}/cM, 14.3/{$\mathcal{S}$}/cS} {
    \foreach \y in {\ya,\yb,\yn} \node[blk=\col] at (\x,\y) {\lab};
    \node at (\x,\ymid) {$\vdots$};
  }
  \draw[brc] (0.85,\yn-0.55) -- (13.7,\yn-0.55)
    node[midway, below=5pt, font=\scriptsize, align=center] {collision $\;\bm{m}\to(\mathbb{I}-S)\,\bigl(\bm{m}-\bm{m}^{\mathrm{eq}}(\bm{j})\bigr)+\bm{m}^{\mathrm{eq}}(\bm{j})$};
  \draw[brc] (13.85,\yn-0.55) -- (14.75,\yn-0.55)
    node[midway, below=5pt, font=\footnotesize] {streaming};
\end{tikzpicture}}
    \caption{A single LBM time step for $n$ replicas. Each replica is transformed to moment space ($\hat{M}$), \revf{coupled to all other replicas by $n(n-1)$ pairwise rotations ($\mathcal{I}^{-}$),} relaxed ($\mathcal{R}$), \revf{coupled again by the rotations of opposite sign ($\mathcal{I}^{+}$),} transformed back ($\hat{M}^{\top}$), and streamed ($\mathcal{S}$). \revf{Ancillas are omitted here.}}
    \label{fig:mean_field_circuit}
\end{figure}
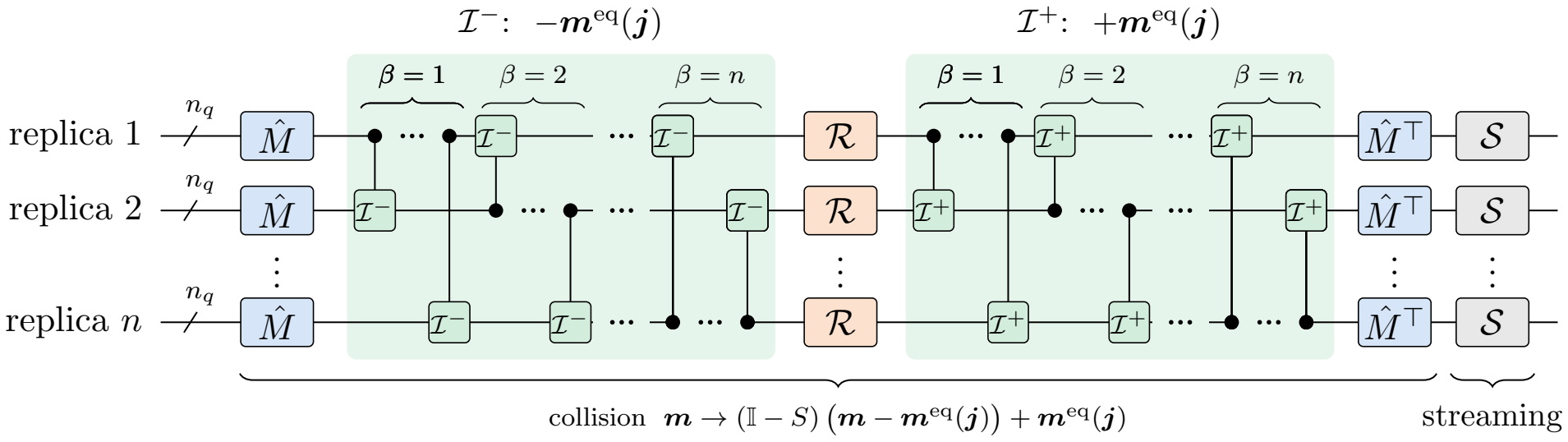

The complete simulation \reva{is} a single quantum circuit without measurements between time steps.
\Cref{fig:mean_field_circuit} shows one lattice Boltzmann time step on $n$ replicas, each of which holds the entire population field in its own register.
The moment transform $\hat{M}$ (\cref{sec:encoding}) maps the velocity amplitudes to moments, and its inverse $\hat{M}^{\top}$ maps them back.
The relaxation $\mathcal{R}$ (\cref{sec:relaxation}) contracts the non-conserved moments by $\mathbb{I}-S$, and the streaming $\mathcal{S}$ (\cref{sec:streaming}) shifts each velocity amplitude to the neighbouring node.
Only the equilibrium injection $\mathcal{I}^{\pm}$ (\cref{sec:injection}) couples the replicas.
It generates the quadratic equilibrium term $\bm{m}^{\mathrm{eq}}(\bm{j})$ through rotations on all $n(n-1)$ ordered replica pairs.
The injection is split into two layers that enclose the relaxation.
$\mathcal{I}^{-}$ subtracts the equilibrium stress, so that $\mathcal{R}$ damps only its non-equilibrium part, and $\mathcal{I}^{+}$ adds it back.
\revf{This conjugated injection} \reva{realises the same} collision $(\mathbb{I}-S)(\bm{m} - \bm{m}^{\mathrm{eq}}) + \bm{m}^{\mathrm{eq}} = (\mathbb{I}-S)\,\bm{m} + S\,\bm{m}^{\mathrm{eq}}$ \reva{while reducing} the drain of the equilibrium source.
Since the relaxation is realised as a unitary dilation, every block, and thus the entire time step, is unitary.
The following sections describe the encoding and the individual blocks for the D1Q3 lattice.
The extension to two and three dimensions is straightforward.
\subsection{Encoding and Moment Transform}
\label{sec:encoding}
Each replica stores the lattice state of one D$d$Q$q$ lattice with $N$ nodes in the amplitudes of a single register.
The populations are split into the rest state $f_i = w_i$, with $\rho = 1$ and $\bm{u} = 0$, and the deviation $\delta f_i = f_i - w_i$.
Since the rest state is a fixed point of collision and streaming, only the deviation evolves in time.
Streaming and relaxation are linear and therefore act on $\delta f_i$ as on $f_i$.
For the equilibrium, \revf{the normalisation and symmetry of the weights, $\sum_i w_i = 1$ and $\sum_i w_i\,\bm{c}_i = 0$, yield}
\begin{equation} \label{eq:enc_momentum}
    \delta\rho = \rho - 1 = \sum_i \delta f_i, \qquad \bm{j} = \sum_i \delta f_i\,\bm{c}_i.
\end{equation}
The amplitude encoding therefore stores only the deviation.
\revf{Since the deviation is small, the rest state would otherwise take most of the norm, and the finite-$n$ error would be large relative to the flow.}
Two factors adapt the deviation to the quantum register.
The weighting by $1/\sqrt{w_i}$ renders the moment transform orthogonal, as shown below, and $\lambda$ scales the field.
The amplitudes thus read 
\begin{equation} \label{eq:enc_y}
    y_i(\bm{x},t) = \frac{\tilde{f}_i(\bm{x},t)}{\lambda}, \qquad \tilde{f}_i = \frac{\delta f_i}{\sqrt{w_i}}, \qquad \lambda^2 = \frac{1}{\eta_f}\sum_{i,\bm{x}} \tilde{f}_i(\bm{x}, 0)^2,
\end{equation}
where $\lambda$ is chosen such that the initial field has a prescribed squared norm $\eta_f = \sum_{i,\bm{x}} y_i(\bm{x}, 0)^2$.
Since the amplitudes are real, negative deviations are simply stored with a negative sign.\par
The state of one replica (\cref{fig:block_moment}) is 
\begin{equation} \label{eq:enc_state}
    \ket{\psi} = \Gamma\Bigl(\sqrt{\eta_r}\,\ket{r} + \sum_{i,\bm{x}} y_i(\bm{x})\,\ket{i}\ket{\bm{x}}\Bigr),
    \qquad
    \Gamma = \frac{1}{\sqrt{\eta_f + \eta_r}},
\end{equation}
where $\ket{i}$ and $\ket{\bm{x}}$ denote the basis states of the velocity and position registers, and $\Gamma$ normalises the state.
The state $\ket{r}$ \reva{is the reference of \cref{sec:mean_field} and} represents an equilibrium source of weight $\eta_r$, which feeds the injection (\cref{sec:injection}).
Initially, the flow carries the probability weight $\eta_f/(\eta_f + \eta_r)$ and the source the remainder.
Their ratio $\zeta = \eta_f/\eta_r$ is the flow-to-source weight ratio at $t = 0$.\par
\begin{figure}[htbp]
    \centering
    \resizebox{\circuitscale\width}{!}{
\begin{tikzpicture}[x=1cm, y=1cm, font=\small,
  codemat/.style={matrix of math nodes, anchor=center, column sep=0pt, row sep=0pt, inner sep=1pt,
                  nodes={font=\footnotesize, text width=1.05cm, align=center,
                         text height=2.0ex, text depth=0.7ex, inner sep=1.5pt}}]
  \replicawiresbase{3.2}
  \node[qblk=cM, minimum height=1.0cm, minimum width=0.95cm] at (1.6,-0.275) {$\hat{M}$};
  \matrix (V) [codemat] at (7.6,0.5) {
    \sqrt{2/3} & \sqrt{1/6} & \sqrt{1/6} & 0\\
    0 & 1/\sqrt2 & -1/\sqrt2 & 0\\
    -1/\sqrt3 & 1/\sqrt3 & 1/\sqrt3 & 0\\
    0 & 0 & 0 & 1\\};
  \matrix (VT) [codemat] at (7.6,-2.8) {
    \sqrt{2/3} & 0 & -1/\sqrt3 & 0\\
    \sqrt{1/6} & 1/\sqrt2 & 1/\sqrt3 & 0\\
    \sqrt{1/6} & -1/\sqrt2 & 1/\sqrt3 & 0\\
    0 & 0 & 0 & 1\\};
  \foreach \m/\lab in {V/{$\hat{M}=$}, VT/{$\hat{M}^{\top}=$}} {
    \begin{scope}[on background layer]
      \fill[cM, rounded corners=2pt] (\m-1-1.north west) rectangle (\m-3-3.south east);
    \end{scope}
    \draw[line width=0.6pt] ([xshift=3pt]\m.north west) -- (\m.north west) -- (\m.south west) -- ([xshift=3pt]\m.south west);
    \draw[line width=0.6pt] ([xshift=-3pt]\m.north east) -- (\m.north east) -- (\m.south east) -- ([xshift=-3pt]\m.south east);
    \node[anchor=east, font=\small] at ([xshift=-0.15cm]\m.west) {\lab};
    \foreach \c/\code in {1/{\texttt{00}}, 2/{\texttt{01}}, 3/{\texttt{10}}, 4/{\texttt{11}}} {
      \node[font=\scriptsize, text=black!65, anchor=base] at ([yshift=0.12cm]\m-1-\c.center |- \m.north) {\code};
      \node[font=\scriptsize, text=black!65, anchor=west] at ([xshift=0.15cm]\m.east |- \m-\c-4.center) {\code};}
  }
\end{tikzpicture}}
    \caption{
        \reva{Registers of one replica (D1Q3) and the moment transform $\hat{M}$. 
        The replica holds the velocity qubits $i_0, i_1$, the $p$ position qubits $\bm{x}$ and the history register (\cref{sec:relaxation}). 
        Its flag $h_0$ marks dissipated amplitude, and its $b$ qubits $h_{>0}$ store the time step of the dissipation. 
        $\hat{M}$ is a two-qubit gate on $i_0, i_1$ and thus transforms all $N$ nodes at once without changing the source state $\ket{11}$.}
    }
    \label{fig:block_moment}
\end{figure}
In the velocity register \revf{$\ket{i} = \ket{i_1 i_0}$}, every direction is encoded in two qubits, whose basis states $\ket{00}$, $\ket{01}$ and $\ket{10}$ represent $c = 0, +1, -1$.
Its unused fourth state $\ket{11}$ hosts the source, placed on the basis state $\ket{r} = \ket{11}\ket{0\dots0}$ with all velocity qubits set to $1$ and all position qubits set to $0$.
Thus, no additional qubit is required to represent the source.\par
Positions are addressed by \revf{$p = \log_2 N$} qubits \revf{$x_0, \dots, x_{p-1}$, the binary digits of the node index $\bm{x} = \sum_{\ell} x_\ell\,2^\ell$}.
To mark the amplitude dissipated by the relaxation, each replica carries a \revf{history register of $b + 1 = \lceil\log_2 T\rceil + 1$ qubits, which records the time step of the dissipation} (\cref{sec:relaxation}).
Together with \revf{$a$} ancillas shared by all replicas, the circuit requires a total of
\begin{equation} \label{eq:enc_qubits}
    q_{\mathrm{tot}} = n\,\bigl(2d + \revf{p + b + 1}\bigr) + \revf{a}
\end{equation}
qubits.
\revf{For the incompressible equilibrium, $a = \lceil p/2 \rceil + 1$ ancillas evaluate the controls of the pair rotations in the injection (\cref{sec:injection}).
The compressible equilibrium requires one additional ancilla, which couples the density of a third replica into the rotation.}
The initial state can be prepared exactly by a binary tree of uniformly controlled $R_y$ rotations \cite{Mottonen.2005}, one level per \revf{velocity and position qubit, while the history register remains in $\ket{0}$.}
\revf{Because all amplitudes are real, no phase rotations are needed.
For an arbitrary initial state, the tree requires $\mathcal{O}(4^d N)$ CNOTs per replica, a worst-case cost that is linear in $N$.}\footnote{Flow simulations usually initialise populations at the equilibrium of smooth density and velocity fields \cite{Kruger.2017, Mei.2006}. 
The equilibrium splits the initial state into a sum of a few products, each with a fixed velocity-register state and a spatial profile of density, momentum, or momentum flux.
Their smoothness limits each profile to $N_{\mathrm{F}} \ll N$ Fourier coefficients, which the Fourier series loader prepares with $\mathcal{O}(N_{\mathrm{F}} + \log^2 N)$ gates \cite{Moosa.2024}.}
\revf{It arises only once, whereas the cost per time step grows polylogarithmically in $N$.}\par 
The collision is performed in moment space, \revf{which requires a unitary moment transform.
For D1Q3, the Hermite polynomials $H_0 = 1$, $H_1 = c$, and $H_2 = c^2 - c_s^2$ meet this requirement, as they} are orthogonal with respect to the lattice weights \cite{Coreixas.2019, Yao.2026}
\begin{equation} \label{eq:hermite_orth}
    \revf{\sum_i w_i\,H_k(c_i)\,H_l(c_i) = h_k\,\delta_{kl}, \qquad h_k = \bigl(1,\; c_s^2,\; 2c_s^4\bigr).}
\end{equation}
\revf{Owing to the $1/\sqrt{w_i}$ weighting in \cref{eq:enc_y}, the rows of $\hat{M}$ are the normalised products $\sqrt{w_i/h_k}\,H_k(c_i)$, and $\hat{M}$ maps the amplitudes directly to the moments by}
\begin{equation} \label{eq:moment_matrix}
    \hat{\bm{m}} = \hat{M}\bm{y} = \frac{1}{\lambda}\bigl(\delta\rho,\; J,\; \Pi\bigr)^{\reva{\top}}\revf{.}
\end{equation}
Here, $\delta\rho = \rho - 1$ is the density deviation, $J = j/c_s$ the scaled momentum, and $\Pi = \bigl(\sum_i c_i^2 f_i - \rho\, c_s^2\bigr)/(\sqrt{2}\,c_s^2)$ the normalised stress.\par
$\hat{M}$ is realised as a two-qubit gate on the velocity qubits, acting as the identity on the basis state $\ket{11}$.
For the tensor-product lattices D2Q9 and D3Q27, the moment \reva{transform is the tensor product $\hat{M}^{\otimes d}$ of the one-dimensional one}.
$\hat{M}$ acts on the flow degrees of freedom at all $N$ nodes in superposition.
Each direction requires one two-qubit unitary, which decomposes into at most two CNOTs and single-qubit rotations.
The cost is thus $\mathcal{O}(d)$ elementary gates per replica and step, independent of $N$.
\subsection{Relaxation}
\label{sec:relaxation} 
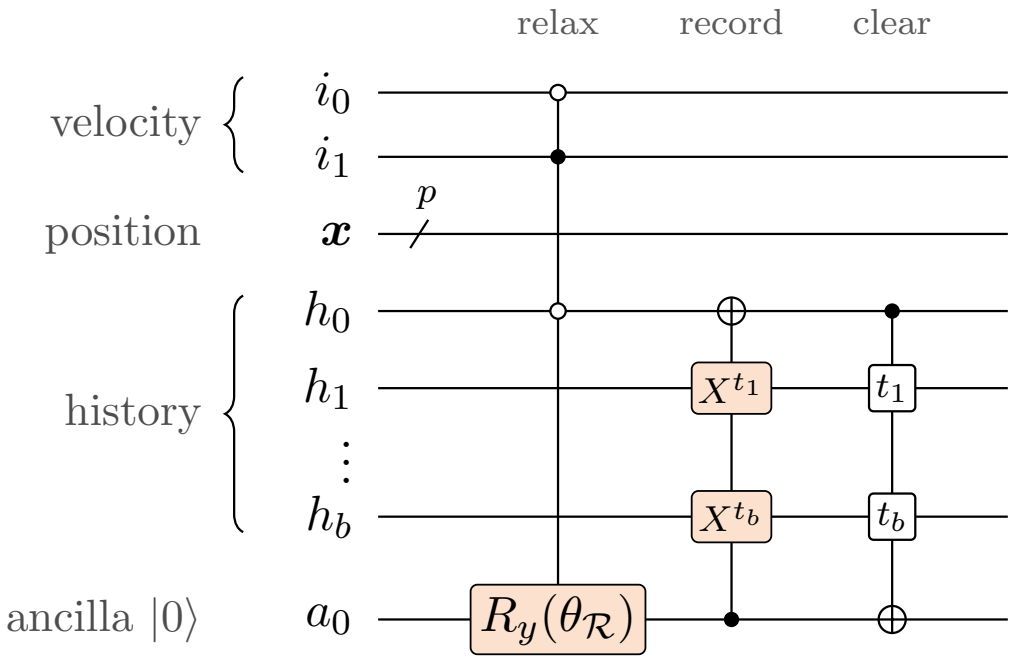
\begin{figure}[htbp]
    \centering
    \resizebox{\circuitscale\width}{!}{
\begin{tikzpicture}[x=1cm, y=1cm, font=\small]
  \def\xend{4.9}
  \def\yva{0}\def\yvb{-0.5}\def\yx{-1.1}
  \def\yh{-1.7}\def\yha{-2.3}\def\yhdots{-2.77}\def\yhL{-3.3}
  \def\yaa{-4.1}
  \foreach \y/\lab in {\yva/{$i_0$}, \yvb/{$i_1$}} {
    \draw[qwire] (0,\y) -- (\xend,\y); \node[left] at (-0.05,\y) {\lab};}
  \draw[qwire] (0,\yx) -- (\xend,\yx); \node[left] at (-0.05,\yx) {$\bm{x}$};
  \qslash{(0.32,\yx)}{$p$}
  \qbracenote{\yvb}{\yva}{velocity}
  \qnoteat{\yx}{position}
  \foreach \y/\lab in {\yh/{$h_0$}, \yha/{$h_1$}, \yhL/{$h_b$}} {
    \draw[qwire] (0,\y) -- (\xend,\y); \node[left] at (-0.05,\y) {\lab};}
  \node[left] at (-0.05,\yhdots) {$\vdots$};
  \qbracenote{\yhL}{\yh}{history}
  \ancillaregs{\yaa}{\xend}{a_0}
  \draw[qlink] (1.4,\yva) -- (1.4,\yaa);
  \qoctrl{(1.4,\yva)} \qctrl{(1.4,\yvb)} \qoctrl{(1.4,\yh)}
  \node[qblk=cR] at (1.4,\yaa) {$R_y(\theta_{\mathcal{R}})$};
  \draw[qlink] (2.75,\yh) -- (2.75,\yaa);
  \qtarg{(2.75,\yh)} \qctrl{(2.75,\yaa)}
  \foreach \y/\k in {\yha/1, \yhL/b}
    \node[qblk=cR, minimum width=0.62cm, minimum height=0.4cm, inner sep=0.8pt, font=\scriptsize] at (2.75,\y) {$X^{t_{\k}}$};
  \draw[qlink] (4.0,\yh) -- (4.0,\yaa);
  \qctrl{(4.0,\yh)} \qtarg{(4.0,\yaa)}
  \foreach \y/\k in {\yha/1, \yhL/b}                  
    \node[draw, fill=white, rounded corners=1pt, line width=0.5pt, inner sep=1pt, minimum size=0.36cm,
          font=\scriptsize] at (4.0,\y) {$t_{\k}$};
  \foreach \x/\lab in {1.4/{relax}, 2.75/{record}, 4.0/{clear}}
    \node[font=\scriptsize, text=black!65] at (\x,0.55) {\lab};
\end{tikzpicture}}
    \caption{Relaxation $\mathcal{R}$ of one replica \revf{in time step $t$} (D1Q3). \revf{A rotation $R_y(\theta_{\mathcal{R}})$ of the ancilla $a_0$, controlled by the stress state $\ket{10}$ and by $h_0$ in $\ket{0}$, splits off the dissipated amplitude. CNOTs from $a_0$ record it in the history register as $\ket{1}_{h_0}$ and the binary digits of $t-1$ \reva{in $h_1, \dots, h_b$}. An $X$ on $a_0$, controlled on this record, then returns $a_0$ to $\ket{0}$.}}
    \label{fig:block_relaxation}
\end{figure}

The relaxation realises the contraction $\hat{\bm{m}} \mapsto (\mathbb{I}-S)\,\hat{\bm{m}}$ of the collision (\cref{fig:block_relaxation}).
It acts on the state modified by $\mathcal{I}^{-}$, whose stress is reduced to its non-equilibrium part $\hat{m}_{\Pi}^{\mathrm{neq}} = \hat{m}_{\Pi} - \hat{m}_{\Pi}^{\mathrm{eq}}$.
Since density and momentum are conserved, in D1Q3 the contraction damps the non-equilibrium stress $\hat{m}_{\Pi}^{\mathrm{neq}}$.
In the basis $(\delta\rho, J, \Pi)$ the relaxation matrix reads $S = \mathrm{diag}(0, 0, s)$ with $s = 1/\tau$.
After $\mathcal{I}^{-}$ \revf{at time step $t$}, the velocity register is in the moment basis, and one replica is in state
\begin{equation} \label{eq:rel_state1}
    \ket{\psi_t} = \bigl(\psi_r(t)\,\ket{r} + \Gamma\ket{\hat{\bm{m}}_t}\bigr)\ket{0}_{h} + \sum_{t'=1}^{t-1}\ket{\phi_{t'}}\ket{1,\,t'-1}_{h},
\end{equation}
where \revf{$\ket{\cdot}_{h}$ denotes the history register and
\begin{equation} \label{eq:rel_state2}
    \ket{\hat{\bm{m}}_t} = \sum_{\bm{x}}\bigl(\hat{m}_{\delta\rho}(\bm{x},t)\ket{00} + \hat{m}_{J}(\bm{x},t)\ket{01} + \hat{m}^{\mathrm{neq}}_{\Pi}(\bm{x},t)\ket{10}\bigr)\ket{\bm{x}}
\end{equation}
the unnormalised moment state of the flow.
Starting from $\Gamma\sqrt{\eta_r}$ (\cref{eq:enc_state}), the source amplitude $\psi_r(t)$ changes from step to step, since injection exchanges amplitude between the source and the stress (\cref{sec:injection}).
The unnormalised states $\ket{\phi_{t'}}$ of the velocity and position registers hold the amplitude dissipated in earlier steps $t'$, recorded by $\ket{1}_{h_0}$ and the binary digits of $t'-1$.}\par 
\revf{\reva{Each relaxation step multiplies the non-equilibrium stress amplitudes by $1-s$ and adds one such state holding the dissipated amplitude.}}
For $s \neq 0$, this contraction is not unitary.
Since $|1-s| \le 1$, the factor can be written as a cosine. 
The contraction is thus realised by a unitary dilation.
A rotation $R_y(\theta_{\mathcal{R}})$ of \revf{a shared ancilla $a_0$, initially in $\ket{0}$,} with $\theta_{\mathcal{R}} = 2\arccos(1-s)$, controlled by the stress state $\ket{10}$ and \revf{$h_0$} in $\ket{0}$, shrinks the stress component in its $\ket{0}$ subspace and moves the remainder into its $\ket{1}$ subspace.
This entangles the stress component with the ancilla
\begin{equation} \label{eq:rel_split}
    \revf{\hat{m}_{\Pi}^{\mathrm{neq}}}\ket{10}\ket{0}_{\reva{a_0}}
    \;\longmapsto\;
    \underbrace{(1-s)\,\revf{\hat{m}_{\Pi}^{\mathrm{neq}}}\ket{10}\ket{0}_{\reva{a_0}}}_{\text{relaxed stress}}
    + \underbrace{\sqrt{s(2-s)}\,\revf{\hat{m}_{\Pi}^{\mathrm{neq}}}\ket{10}\ket{1}_{\reva{a_0}}}_{\text{dissipated amplitude}}.
\end{equation}
The norm is preserved, since $(1-s)^2 + s(2-s) = 1$.
For over-relaxation, $1 < s \le 2$, the angle $\theta_{\mathcal{R}}/2$ exceeds $\pi/2$, and the sign change of the stress follows from the rotation.
The admissible range $0 \le s \le 2$ coincides with the linear stability range of the BGK collision.\par
\revf{The history register then takes over the dissipated amplitude\reva{, marking it} with $\ket{1}_{h_0}$ and the current time step\reva{, so that a controlled $X$ can return the ancilla to $\ket{0}$}.
The stored step distinguishes the amplitude dissipated in the current step from that of earlier steps.
Since all later rotations and injections are controlled on $h_0$ in $\ket{0}$, the flow in the subspace $\ket{0}_{h_0}$ evolves exactly under $\mathbb{I}-S$.\footnote{One may ask whether the dissipated amplitude could refill the source, which the injection slowly drains (\cref{sec:injection}).
A coupling of two replicas can return it with the correct sign, but only in the mean-field limit.
At finite $n$, however, the coupling also runs in reverse and spreads source amplitude over all $qNt$ dissipated basis states, one per velocity, node, and past time step.
This loss grows with their number $qNt$ and outweighs the refill unless $n \gg qNt$.}}\par
\revf{At most one CNOT per history register qubit writes the record, and one controlled $X$ clears the ancilla.
Since the register has $b+1 = \lceil\log_2 T\rceil + 1$ qubits, and an idle qubit of another register serves as a borrowed ancilla for the controlled $X$, the record costs $\mathcal{O}(\log T)$ gates.}
The construction carries over to D2Q9, D3Q27 and the MRT model in the Hermite basis.
Every non-conserved moment $k$ relaxes with its own angle $\theta_{\mathcal{R},k} = 2\arccos(1-s_k)$, and all angles are combined in the same uniformly controlled rotation.
With its $2d+1$ controls, none of which lie in the position register, it acts on all $N$ nodes in superposition.
\revf{Since all moments dissipate into the same ancilla and only the time step is recorded, the history register is independent of the lattice and of the number of relaxed moments.}
Only a bulk viscosity that differs from the shear viscosity requires an additional rotation of the diagonal stresses before and after the relaxation.
\subsection{Equilibrium Injection}
\label{sec:injection} 
In the scaled moments of \cref{eq:moment_matrix}, density and momentum are conserved and equal their equilibria, $\hat{m}_{\delta\rho}^{\mathrm{eq}} = \hat{m}_{\delta\rho}$ and $\hat{m}_J^{\mathrm{eq}} = \hat{m}_J$.
\reva{Only the equilibrium of the stress depends nonlinearly on the moments, which} for the incompressible second-order equilibrium of D1Q3 \cite{He.1997} reads $\hat{m}_{\Pi}^{\mathrm{eq}} = \frac{\lambda}{\sqrt{2}}\,\hat{m}_J^2$.
\revf{The injection is applied in two layers around the relaxation, which together form the collision $\hat{m}_{\Pi}^{*} = (1-s)\,(\hat{m}_{\Pi} - \hat{m}_{\Pi}^{\mathrm{eq}}) + \hat{m}_{\Pi}^{\mathrm{eq}}$ (\cref{eq:2.5}).
The layer $\mathcal{I}^{-}$ before the relaxation subtracts and the layer $\mathcal{I}^{+}$ after it adds the nonlinear part $\hat{m}_{\Pi}^{\mathrm{eq}}$, which is quadratic in the momentum.
Since a unitary operation cannot create amplitude, the injection rotates amplitude from the source $\ket{r}$ into the stress of an active replica.
A control replica \reva{conditions the rotation on} its momentum state and thus introduces the quadratic dependence on $\hat{m}_J$.
The nonlinear term $F_2$ of \cref{eq:mf_problem} thereby becomes a two-body interaction between the active and the control replica.}\par
For an ordered pair of an active replica $\alpha$ and a control replica $\beta$, the injection applies $\mathcal{I}_{\alpha\leftarrow\beta} = \exp(G_{\alpha\leftarrow\beta})$ with the generator
\begin{equation} \label{eq:inj_generator}
    G_{\alpha\leftarrow\beta} = \theta_{\mathcal{I}}\sum_{\bm{x}}\Bigl(\ket{10,\bm{x}}\!\bra{r} - \ket{r}\!\bra{10,\bm{x}}\Bigr)_{\alpha} \otimes \ket{01,\bm{x}}\!\bra{01,\bm{x}}_{\beta},
\end{equation} 
restricted to $h_0$ in $\ket{0}$ for both replicas.
\revf{Since the angle $\theta_{\mathcal{I}}$ is a constant, the flow enters} only through the probability \revf{$\lvert\braket{01,\bm{x}|\psi}\rvert^2 = \Gamma^2\hat{m}_J(\bm{x})^2$ of finding replica $\beta$ in its momentum state $\ket{01,\bm{x}}_{\beta}$}.
Tracing out its $n-1$ partners, replica $\alpha$ therefore evolves under the effective generator
\begin{equation} \label{eq:inj_meanfield}
    \bar{G} = (n-1)\,\theta_{\mathcal{I}}\sum_{\bm{x}} \Gamma^2\hat{m}_J(\bm{x})^2\,\Bigl(\ket{10,\bm{x}}\!\bra{r} - \ket{r}\!\bra{10,\bm{x}}\Bigr).
\end{equation}
\revf{To first order, the stress at each node gains}
\begin{equation} \label{eq:inj_increment}
    \Gamma\,\hat{m}_{\Pi}(\bm{x}) \;\longmapsto\; \Gamma\,\hat{m}_{\Pi}(\bm{x}) + \underbrace{\psi_r(t)}_{\text{source}}\;\underbrace{(n-1)\,\theta_{\mathcal{I}}}_{\text{angle}}\;\underbrace{\Gamma^2\hat{m}_J(\bm{x})^2}_{\text{control probability}},
\end{equation}
which is quadratic in the momentum.
With the pair angle set to
\begin{equation} \label{eq:inj_angle}
    \theta_{\mathcal{I}} = \revf{\pm}\frac{\lambda}{\Gamma^2\,(n-1)\sqrt{2\eta_r}},
\end{equation}
\revf{with $+$ in $\mathcal{I}^{+}$ and $-$ in $\mathcal{I}^{-}$,} the first-order increment equals \revf{$\pm\hat{m}_{\Pi}^{\mathrm{eq}}$ as long as $\psi_r(t) \approx \Gamma\sqrt{\eta_r}$}, and the collision is complete.\footnote{Since $\theta_{\mathcal{I}}$ is fixed, the increment weakens as the source drains.
With a single layer, the relaxation would dissipate a fraction $s$ of the injected equilibrium stress at each step, which the source would have to replace.
The conjugated injection exposes only the non-equilibrium part to the relaxation.
For a flow close to equilibrium, it thus saves a relative source amplitude of $s(1-s/2)\,\bar{\theta}_{\mathcal{I}}^2$ per step to second order in $\bar{\theta}_{\mathcal{I}}$ (\cref{eq:inj_scale_angle}), at the cost of a second layer.
The remaining drain can be compensated within the circuit by weighting each pair-rotation angle with $\tfrac{3}{2} - \psi_r^2/(2\Gamma^2\eta_r)$, the first-order approximation of $\Gamma\sqrt{\eta_r}/\psi_r$, where $\psi_r^2$ is the source probability of a spectator replica.
Its constant part rescales the pair angle, whereas the source probability enters through $n-2$ additional three-replica rotations per pair, each controlled on the source state of one spectator.
This correction is not needed for the cases considered here.}
The quadratic equilibrium is thus never computed but follows from the control probability.\par
The increment of \cref{eq:inj_increment} neglects that each layer is a finite rotation from $\ket{r}$ towards $\ket{\Pi^{\mathrm{eq}}}$, by the angle
\begin{equation} \label{eq:inj_scale_angle}
    \pm \bar{\theta}_{\mathcal{I}} = \frac{\lambda}{\sqrt{2\eta_r}}\,\Bigl(\sum_{\bm{x}}\hat{m}_J(\bm{x})^4\Bigr)^{1/2} \propto \sqrt{\zeta}.
\end{equation}
For the amplitudes $\psi_r = \braket{r|\psi}$, initially $\Gamma\sqrt{\eta_r}$, and $\psi_{\Pi} = \braket{\Pi^{\mathrm{eq}}|\psi}$ of the stress along $\ket{\Pi^{\mathrm{eq}}}$, $\mathcal{I}^{+}$ reads
\begin{equation} \label{eq:inj_finite}
    \psi_{\Pi}' = \psi_{\Pi}\cos\bar{\theta}_{\mathcal{I}} + \psi_r\sin\bar{\theta}_{\mathcal{I}},
    \qquad
    \psi_r' = \psi_r\cos\bar{\theta}_{\mathcal{I}} - \psi_{\Pi}\sin\bar{\theta}_{\mathcal{I}}.
\end{equation}
Only the term $\psi_r\sin\bar{\theta}_{\mathcal{I}} \approx \psi_r\bar{\theta}_{\mathcal{I}}$ is the desired increment.
The rotation additionally shrinks the existing stress by $\cos\bar{\theta}_{\mathcal{I}} \approx 1 - \bar{\theta}_{\mathcal{I}}^2/2$ and drains the source by $\psi_{\Pi}\sin\bar{\theta}_{\mathcal{I}}$.
In $\mathcal{I}^{-}$, the same term refills the source, so that per step the source changes only by $s\,\bar{\theta}_{\mathcal{I}}\,\psi_{\mathrm{neq}}$, with the non-equilibrium stress $\psi_{\mathrm{neq}} = \psi_{\Pi} - \psi_r\bar{\theta}_{\mathcal{I}}$.
These deviations form the injection error of order $\bar{\theta}_{\mathcal{I}}^2 \propto \zeta$ per step.
In addition, the change of the source accumulates over the steps and scales the increment by $\psi_r/(\Gamma\sqrt{\eta_r})$, since $\theta_{\mathcal{I}}$ is fixed.
Both remain small for a strong source and are further discussed in \cref{sec:readout}.\par
\begin{figure}[htbp]
    \centering
    \resizebox{\circuitscale\width}{!}{\begin{minipage}{395pt}\centering
\begin{tikzpicture}[x=1cm, y=1cm, font=\small]
  \def\xend{9.9}
  \def\ya{0}\def\yb{-3.1}            
  \def\yan{-6.2}                     
  \replicaregs{\ya}{\xend}{\alpha}
  \replicaregs{\yb}{\xend}{\beta}
  \def\aio{0}\def\aii{-0.5}\def\ax{-1.1}\def\ad{-1.7}
  \def\bio{-3.1}\def\bii{-3.6}\def\bx{-4.2}\def\bd{-4.8}
  \def\ta{-6.2}\def\tb{-6.7}\def\tdots{-7.1}\def\tc{-7.55}\def\tf{-8.05}
  \foreach \y/\lab in {\ta/{$a_0$}, \tb/{$a_1$}, \tc/{$a_{p/2-1}$}, \tf/{$\mathrm{ctl}$}} {
    \draw[qwire] (0,\y) -- (\xend,\y); \node[left] at (-0.05,\y) {\lab};}
  \node[left] at (-0.05,\tdots+0.08) {$\vdots$};
  \draw[qbraceu] (-1.25,\tf-0.12) -- (-1.25,\ta+0.12) node[midway, left=5pt, qnote, align=right] {ancillas\\$|0\rangle$};
  \begin{scope}[on background layer]
    \fill[cI!35, rounded corners=3pt] (2.5,0.35) rectangle (7.7,\tf-0.3);
  \end{scope}
  \foreach \x/\lab in {1.0/{P}, 9.2/{P^{\dagger}}}
    \node[qblk=cI, minimum height=0.9cm] at (\x,-3.35) {$\lab$};
  \foreach \x in {1.95, 8.25} {
    \draw[qlink] (\x,\bio) -- (\x,\tf);
    \qoctrl{(\x,\bio)} \qoctrl{(\x,\bii)} \qoctrl{(\x,\bd)} \qtarg{(\x,\tf)}}
  \foreach \x/\lab in {2.9/{W}, 7.3/{W^{\dagger}}} {
    \draw[qlink] (\x,\aio) -- (\x,\bx);
    \qoctrl{(\x,\aio)}
    \node[qblk=cI] at (\x,\ax) {$\lab$};
    \qctrl{(\x,\bx)}}
  \foreach \x/\lab in {3.95/{AND}, 6.25/{AND^{\dagger}}} {
    \draw[qlink] (\x,\aii) -- (\x,\tc);
    \qctrl{(\x,\aii)} \qoctrl{(\x,\ax)}
    \node[qblk=cI, minimum height=1.85cm, minimum width=0.8cm, font=\scriptsize] at (\x,{(\ta+\tc)/2}) {$\mathrm{\lab}$};}
  \draw[qlink] (5.1,\aio) -- (5.1,\tf);
  \qoctrl{(5.1,\ad)} \qctrl{(5.1,\tc)} \qctrl{(5.1,\tf)}
  \node[qblk=cI] at (5.1,\aio) {$R_y(-2\theta_{\mathcal{I}})$};
  \foreach \x/\lab in {1.0/{pre-map}, 1.95/{flag}, 2.9/{align}, 3.95/{AND}, 5.1/{rotate}, 6.25/{AND$^\dagger$},
                       7.3/{align$^\dagger$}, 8.25/{flag$^\dagger$}, 9.2/{pre-map$^\dagger$}}
    \node[font=\scriptsize, text=black!65] at (\x,0.6) {\lab};
  \draw[qbraceu] (7.65,\tf-0.45) -- (2.55,\tf-0.45) node[midway, below=5pt, qnote] {for every active replica $\alpha \neq \beta$};
\end{tikzpicture}
\par\vspace{0.5cm}
\begin{tikzpicture}[x=1cm, y=1cm, font=\small]
  \def\yr{-0.5}   
  \foreach \x/\lab in {-0.2/{pre-map $P$}, 4.45/{align $W$}, 9.2/{AND}}
    \node[font=\footnotesize\bfseries] at (\x,0.55) {\lab};
  \foreach \k/\lab in {0/{$i_0^{\beta}$}, 1/{$i_1^{\beta}$}} {
    \draw[qwire] (-1.6,\k*\yr) -- (1.2,\k*\yr); \node[left] at (-1.65,\k*\yr) {\lab};}
  \node[qblk=white, minimum width=0.45cm] at (-0.2,0) {$X$};
  \foreach \k/\lab in {0/{$i_0^{\alpha}$}, 1/{$x_0^{\alpha}$}, 2/{$x_1^{\alpha}$}, 4/{$x_{p-1}^{\alpha}$},
                       5/{$x_0^{\beta}$}, 6/{$x_1^{\beta}$}, 8/{$x_{p-1}^{\beta}$}} {
    \draw[qwire] (3.4,\k*\yr) -- (5.6,\k*\yr); \node[left] at (3.35,\k*\yr) {\lab};}
  \foreach \k in {3, 7} \node[left] at (3.35,\k*\yr+0.08) {$\vdots$};
  \foreach \x/\k in {3.85/1, 4.5/2, 5.15/4} {
    \pgfmathtruncatemacro{\kb}{\k+4}
    \draw[qlink] (\x,0) -- (\x,\kb*\yr);
    \qoctrl{(\x,0)} \qtarg{(\x,\k*\yr)} \qctrl{(\x,\kb*\yr)}}
  \foreach \k/\lab in {0/{$i_1^{\alpha}$}, 1/{$x_0^{\alpha}$}, 2/{$x_1^{\alpha}$}, 3/{$x_2^{\alpha}$}, 4/{$x_3^{\alpha}$},
                       6/{$x_{p-2}^{\alpha}$}, 7/{$x_{p-1}^{\alpha}$}, 8/{$a_0$}, 9/{$a_1$}, 11/{$a_{p/2-2}$},
                       12/{$a_{p/2-1}$}} {
    \draw[qwire] (7.9,\k*\yr) -- (10.5,\k*\yr); \node[left] at (7.85,\k*\yr) {\lab};
    \fill[white] (9.25,\k*\yr-0.05) rectangle (9.75,\k*\yr+0.05);
    \foreach \d in {-0.12,0,0.12} \fill ({9.5+\d},\k*\yr) circle (0.7pt);}
  \foreach \k in {5, 10} \node[left] at (7.85,\k*\yr+0.08) {$\vdots$};
  \foreach \x/\cf/\coa/\cob/\tg in {8.35/0/1/2/8, 8.9/8/3/4/9, 10.1/11/6/7/12} {
    \draw[qlink] (\x,\cf*\yr) -- (\x,\tg*\yr);
    \draw[qlink] (\x,\coa*\yr) -- (\x,\tg*\yr);
    \qctrl{(\x,\cf*\yr)} \qoctrl{(\x,\coa*\yr)} \qoctrl{(\x,\cob*\yr)} \qtarg{(\x,\tg*\yr)}}
\end{tikzpicture}\end{minipage}}
    \caption{
        Pair rotations $\mathcal{I}_{\alpha\leftarrow\beta}$ of the equilibrium injection (D1Q3) for one control replica $\beta$.
        The outer gates act once per control replica and the shaded part is repeated for every active replica $\alpha \neq \beta$.
        Below, $P$, $W$ and the $\mathrm{AND}$ chain are shown at gate level for an even number $p$ of position qubits.
        All Toffoli gates can be realised as relative-phase Toffolis, since they are uncomputed.
    }
    \label{fig:block_injection}
\end{figure}
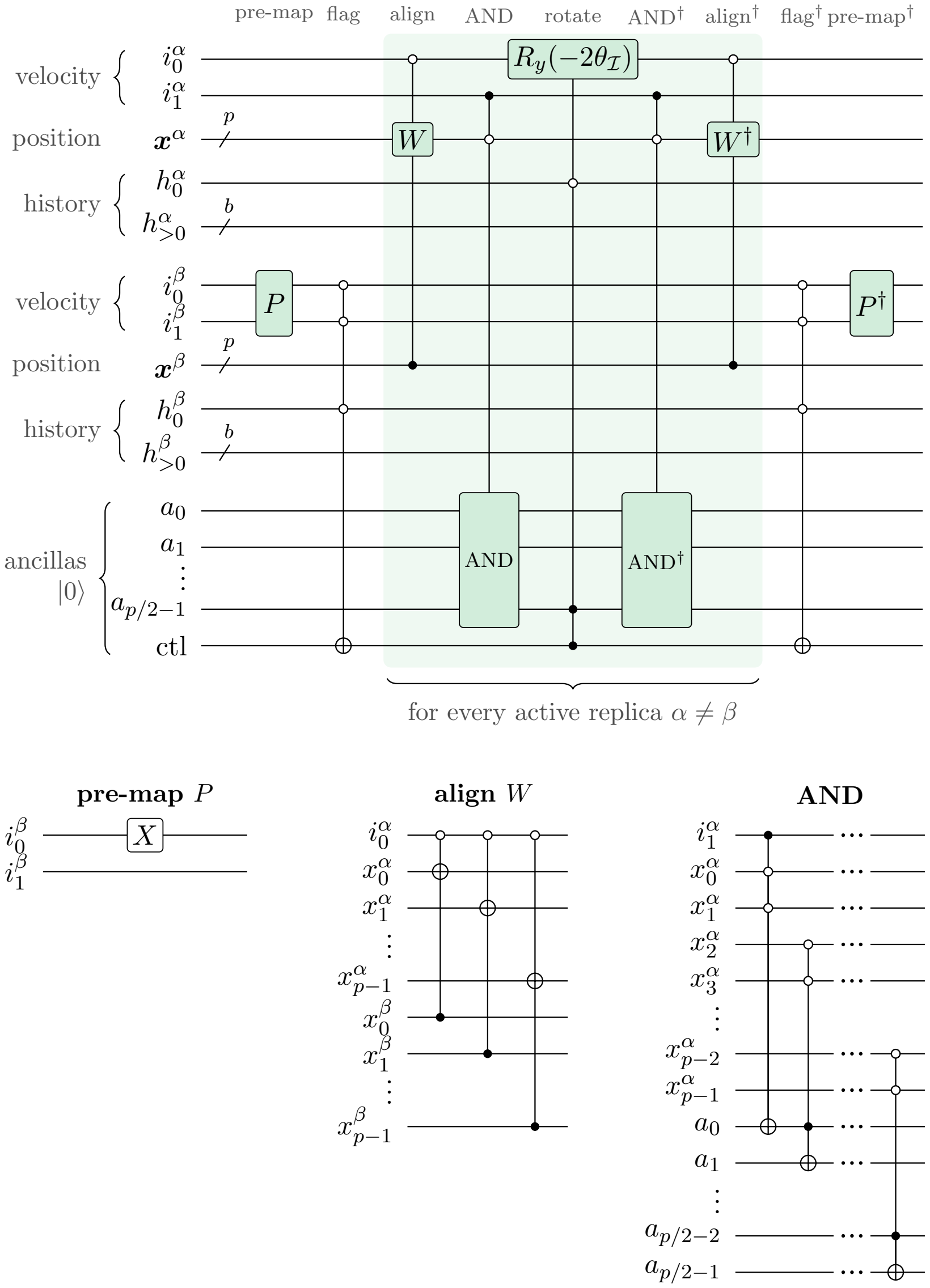

\Cref{fig:block_injection} shows the pair rotations of one control replica $\beta$.
Each computes its conditions into ancillas, rotates and uncomputes them again.
\reva{The pre-map $P$, an $X$ on $i_0$ of $\beta$, maps the momentum state $\ket{01}$ onto $\ket{00}$, so that the control condition of $\beta$, being in this state and not dissipated ($h_0$ in $\ket{0}$), reduces to negative controls.
A single multi-controlled $X$ thus stores this control condition in the flag qubit $\mathrm{ctl}$, once per control replica and layer, for all active replicas.
In D2Q9 and D3Q27, $P$ also maps the shear control states $(\ket{J_a} \pm \ket{J_b})/\sqrt{2}$ onto computational basis states that differ only in a selector qubit, which sets the sign of the rotation angle.}
For each active replica $\alpha$, the alignment $W$ moves its stress from the node of $\beta$ onto the node of the source, so that the two levels of the rotation differ only in $i_0$.
A chain of Toffoli gates collects the remaining conditions of $\alpha$ into the ancillas $a_0, \dots, a_{\reva{\lceil p/2\rceil}-1}$, and the rotation $R_y(-2\theta_{\mathcal{I}})$ on $i_0$, controlled by the last ancilla\reva{,} $\mathrm{ctl}$ \reva{and $h_0$ of $\alpha$ in $\ket{0}$}, realises $\exp(G_{\alpha\leftarrow\beta})$.
Since the chain grows with the number of position qubits, the $n(n-1)$ ordered pairs in each layer require $\mathcal{O}(n^2 \log N)$ gates per time step, which dominates the cost for $n \gtrsim \log N$.\par
\revf{The pair rotations are applied as a product of exponentials instead of the exponential of their sum in \cref{eq:mf_generator}.
Their fixed order breaks the permutation symmetry of the replicas, unlike the sum.
Rotations with different active replicas commute, since the injection does not change the momentum state of a control replica.
Rotations with the same active replica draw from the same source and commute only up to order $\theta_{\mathcal{I}}^2$.
In the mean field, however, all control replicas are in the same state, so these rotations reduce to the same generator $\bar{G}/(n-1)$ and their order is irrelevant.
The symmetry is thus broken only by the quantum fluctuations of the control replicas around the mean field.
The symmetry-breaking error scales as $(n-2)/(n-1)^2 \approx 1/n$, vanishes in the mean-field limit, and can be reduced by the same extrapolation (\cref{sec:readout}), provided all runs apply the pair rotations in the same fixed order.}\par
The injection carries over to D2Q9 and D3Q27, where it targets all second-order moments.
The diagonal stresses $\Pi_{aa}^{\mathrm{eq}} \propto J_a^2$ follow from the same construction, with selector bits from the pre-map that identify the component $a$.
The shear stresses $\Pi_{ab}^{\mathrm{eq}} \reva{\propto} J_a J_b$ follow from the difference of the probabilities of the control states $(\ket{J_a} \pm \ket{J_b})/\sqrt{2}$, since $\tfrac{1}{2}(J_a + J_b)^2 - \tfrac{1}{2}(J_a - J_b)^2 = 2J_aJ_b$.
Since the two layers inject the equilibrium itself, the injection is the same for BGK and MRT.
The compressible equilibrium, $\Pi^{\mathrm{eq}} \propto JJ/\rho$, is not polynomial in the moments \reva{because the density appears in the denominator}.
For weakly compressible flows with $\rho \approx 1$, the inverse density can be approximated to first order by $1/\rho \approx 2 - \rho$ \cite{Sanavio.2024}.
The equilibrium thus becomes a cubic polynomial, and the approximation adds the term $-JJ\,\delta\rho$ to the quadratic one.
This term corresponds to $m = 3$ and requires $n(n-1)(n-2)$ three-replica couplings per layer.
\subsection{Streaming}
\label{sec:streaming} 
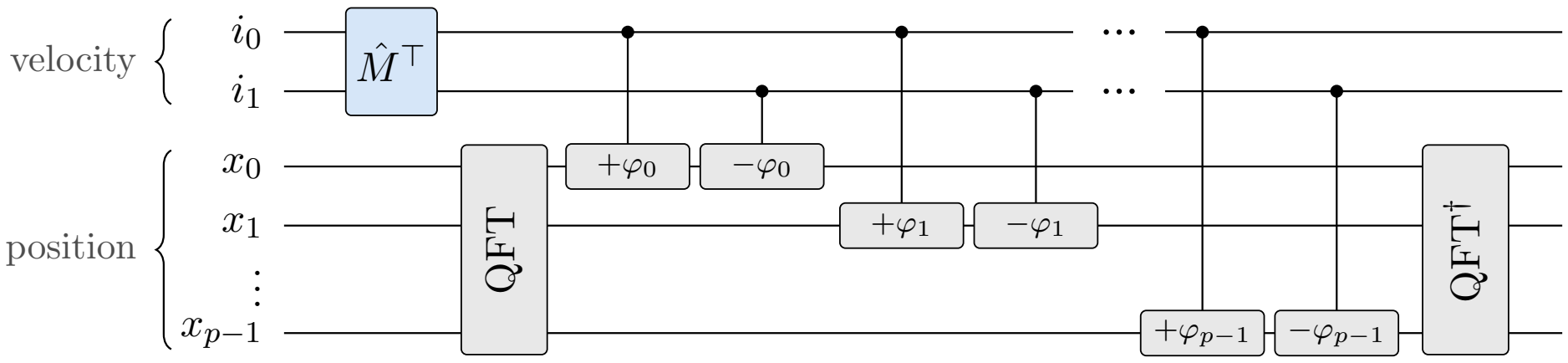
\begin{figure}[htbp]
    \centering
    \resizebox{\circuitscale\width}{!}{
\begin{tikzpicture}[x=1cm, y=1cm, font=\small]
  \def\yva{0}\def\yvb{-0.55}
  \def\yxa{-1.25}\def\yxb{-1.8}\def\yxdots{-2.28}\def\yxm{-2.8}
  \def\xend{11.9}
  \foreach \y/\lab in {\yva/{$i_0$}, \yvb/{$i_1$}, \yxa/{$x_0$}, \yxb/{$x_1$}, \yxm/{$x_{p-1}$}} {
    \draw[qwire] (0,\y) -- (\xend,\y); \node[left] at (-0.05,\y) {\lab};}
  \node[left] at (-0.05,\yxdots) {$\vdots$};   
  \draw[qbraceu] (-1.05,\yvb-0.12) -- (-1.05,\yva+0.12) node[midway, left=5pt, qnote] {velocity};
  \draw[qbraceu] (-1.05,\yxm-0.15) -- (-1.05,\yxa+0.15) node[midway, left=5pt, qnote] {position};
  \node[qblk=cM, minimum height=1.0cm, minimum width=0.85cm] at (1.0,-0.275) {$\hat{M}^{\top}$};
  \node[qblk=cS, minimum height=1.95cm, minimum width=0.8cm] at (2.05,-2.025) {\rotatebox{90}{QFT}};
  \node[qblk=cS, minimum height=1.95cm, minimum width=0.8cm] at (11.0,-2.025) {\rotatebox{90}{QFT$^{\dagger}$}};
  \foreach \yb/\b/\xp in {\yxa/0/3.2, \yxb/1/5.75, \yxm/{p-1}/8.55} {
    \pgfmathsetmacro{\xm}{\xp+1.25}
    \draw[qlink] (\xp,\yva) -- (\xp,\yb); \qctrl{(\xp,\yva)}
    \node[qblk=cS, minimum width=1.15cm, minimum height=0.42cm, font=\scriptsize] at (\xp,\yb) {$+\varphi_{\b}$};
    \draw[qlink] (\xm,\yvb) -- (\xm,\yb); \qctrl{(\xm,\yvb)}
    \node[qblk=cS, minimum width=1.15cm, minimum height=0.42cm, font=\scriptsize] at (\xm,\yb) {$-\varphi_{\b}$};}
  \foreach \y in {\yva,\yvb} {
    \fill[white] (7.35,\y-0.05) rectangle (8.2,\y+0.05);
    \foreach \d in {-0.12,0,0.12} \fill ({7.775+\d},\y) circle (0.7pt);}
\end{tikzpicture}}
    \caption{Inverse moment transform $\hat{M}^{\top}$ and streaming $\mathcal{S}$ of one replica (D1Q3, $N = 2^p$ nodes). The shift is applied in Fourier space as phases $\pm\varphi_\ell$ on the position qubits $x_\ell$, controlled by the velocity qubits. \revf{The history register and the ancillas are not drawn, since no gate acts on them.}}
    \label{fig:block_streaming}
\end{figure}

After the inverse moment transform $\hat{M}^{\top}$, the velocity register returns to the population basis.
The streaming shifts each population along its velocity on the periodic lattice $\ket{i}\ket{\bm{x}} \mapsto \ket{i}\ket{(\bm{x} + \bm{c}_i) \bmod N}$.
\revf{Following Draper \cite{Draper.2000}, as adopted by Schalkers and Möller \cite{Schalkers.2024b}} (\cref{fig:block_streaming}), the shift is performed in Fourier space, where it is diagonal.
Per dimension, it reads
\begin{equation} \label{eq:str_shift}
    S_{c_i} = \mathrm{QFT}^{\dagger} \Bigl(\bigotimes_{\ell=0}^{p-1} P(c_i\,\varphi_\ell)\Bigr)\, \mathrm{QFT},
    \qquad
    \varphi_\ell = 2\pi\,2^\ell/N.
\end{equation}
Here, $\mathrm{QFT}$ is the quantum Fourier transform on the $p = \log_2 N$ position qubits, and $P(\varphi) = \mathrm{diag}(1, e^{i\varphi})$ is the single-qubit phase gate.
Thus, the shift itself needs only one controlled phase gate per position qubit and direction of motion.
However, the two QFTs dominate the cost with $\mathcal{O}(\log^2 N)$ gates per dimension.
The velocity qubits $i_0$ and $i_1$, set for $c_i = +1$ and $c_i = -1$, control the phases $+\varphi_\ell$ and $-\varphi_\ell$.
No phase acts on the rest population ($c_i = 0$).
Likewise, the source $\ket{11}$ remains in place, since both phases cancel.
\reva{The streaming also shifts the dissipated amplitude but leaves the history register unchanged, so that this amplitude never returns to the flow.}
Each replica holds a complete copy of the lattice, so the same circuit streams all $n$ replicas separately.
\subsection{Readout and Post-Processing}
\label{sec:readout}
After the last time step, the field is encoded in the reduced density matrix $\sigma^{(1)}$ of one replica in the subspace \reva{$\ket{0}_{h_0}$}.
Restricted to the source and a single flow state, it reads
\begin{equation} \label{eq:ro_block}
    \sigma^{(1)}\big|_{\{\ket{r},\,\ket{i,\bm{x}}\}} =
    \begin{pmatrix} \psi_r(T)^2 & \Gamma\,y_i(\bm{x})\,\psi_r(T) \\ \Gamma\,y_i(\bm{x})\,\psi_r(T) & \Gamma^2 y_i(\bm{x})^2 \end{pmatrix},
\end{equation} 
where \revf{$\psi_r(T)$ is the source amplitude after the last time step $T$ (\cref{eq:rel_state1}), which differs slightly from its initial value $\Gamma\sqrt{\eta_r}$, since the injection exchanges amplitude with the source}.
A measurement in the computational basis yields only the diagonal, which does not contain the sign of $y_i(\bm{x})$.
The off-diagonal element $\Gamma\,y_i(\bm{x})\,\psi_r(T)$ does, since $\Gamma, \psi_r(T) > 0$ ensure that its sign equals that of $y_i(\bm{x})$.
Dividing the off-diagonal element by $\Gamma$ and $\psi_r(T) = \sqrt{\bra{r}\sigma^{(1)}\ket{r}}$ yields
\begin{equation} \label{eq:enc_readout}
    y_i(\bm{x}) = \frac{\bra{i,\bm{x}}\sigma^{(1)}\ket{r}}{\Gamma\sqrt{\bra{r}\sigma^{(1)}\ket{r}}}.
\end{equation}
To access the off-diagonal element, we mix the source $\ket{r}$ and the flow state $\ket{i,\bm{x}}$ by a two-level rotation $R_y(\pi/2)$, which is a Hadamard gate up to a sign.
The measured probabilities of the two outcomes then contain the off-diagonal element with opposite signs
\begin{equation} \label{eq:ro_rotation}
    P_{i,\bm{x}} = \tfrac{1}{2}\bigl(\sigma_{rr} + \sigma_{ii}\bigr) + \sigma_{ir},
    \qquad
    P_r = \tfrac{1}{2}\bigl(\sigma_{rr} + \sigma_{ii}\bigr) - \sigma_{ir},
\end{equation}
where $\sigma_{rr} = \bra{r}\sigma^{(1)}\ket{r}$, $\sigma_{ii} = \bra{i,\bm{x}}\sigma^{(1)}\ket{i,\bm{x}}$ and $\sigma_{ir} = \bra{i,\bm{x}}\sigma^{(1)}\ket{r}$.
For a pure state, these are the squares $\tfrac{1}{2}\bigl(\psi_r(T) \pm \Gamma\,y_i(\bm{x})\bigr)^2$.
In post-processing, their difference $P_{i,\bm{x}} - P_r = 2\sigma_{ir}$ cancels the diagonal contributions.
A second run without the rotation yields $P_r^{(0)} = \sigma_{rr} = \psi_r(T)^2$, and the field follows as
\begin{equation} \label{eq:ro_field}
    y_i(\bm{x}) = \frac{P_{i,\bm{x}} - P_r}{2\,\Gamma\,\sqrt{P_r^{(0)}}},
\end{equation}
with the populations $f_i(\bm{x}) = \sqrt{w_i}\,\bigl(\sqrt{w_i} + \lambda\,y_i(\bm{x})\bigr)$.
Alternatively, the readout can be performed after the moment transform $\hat{M}$, which acts on the velocity register only and leaves the source unchanged.
The coherences with the source then yield the density deviation $\delta\rho$ and the momentum $\bm{j}$ per node directly.
\reva{A single rotation $R_y(\pi/2)$ reads only one field value per run, as it interferes the source with a single basis state.
To read all nodes at once, the source can first be spread over the lattice by Hadamard gates on the position qubits, controlled on the source, which reduces the circuit variants for $\delta\rho$ and $\bm j$ from $(1+d)N$ to $1+d$.
Each coherence, however, shrinks by $1/\sqrt{N}$ and requires about $N$ times more shots, so the total effort remains the same and only the number of circuit variants decreases.}\par
\reva{The replicas, in turn, reduce the number of shots.
Every shot measures all $n$ of them, and as they share the same reduced state while being correlated only at order $1/n$, each shot yields $n$ nearly independent samples.
Direct sampling thus resolves a field value to the precision $\epsilon$ with $\mathcal{O}\bigl(1/(n\epsilon^2)\bigr)$ shots.}
For a few target quantities, amplitude estimation \cite{Brassard.2002, Suzuki.2020} reduces this to $\mathcal{O}(1/\epsilon)$ applications of the circuit, \revf{independent of $n$, which pays off for $\epsilon < 1/n$}.
It requires the inverse circuit, which exists since the complete circuit is unitary.\par
In addition to the statistical error, the measured field contains three systematic errors.
The finite-$n$ error of \cref{sec:mean_field} and the symmetry-breaking error of \cref{sec:injection} decrease as $1/n$.
\revf{Analogous to a discretisation error in the step size, they form a power series in $1/n$, which allows a classical extrapolation in $n$.
In contrast, the injection error of \cref{sec:injection} reflects the finite weight of the source relative to the flow.
It grows with the ratio $\zeta$ and vanishes only for an infinitely strong source with $\zeta \to 0$.
A spectator correction within the circuit and a second extrapolation in $\zeta$ can reduce it.}\par
\revf{\reva{With both $1/n$ errors, an observable $O(n)$ from a run with $n$ replicas expands into the power series}}
\begin{equation} \label{eq:ro_expansion}
    O(n) = O_\infty + \frac{\kappa_1}{n} + \frac{\kappa_2}{n^2} + \dots,
\end{equation}
where $O_\infty$ is the mean-field limit.
The coefficients $\kappa_k$ do not depend on $n$, provided all runs apply the pair rotations according to the same fixed rule.
Runs with different $n$ therefore let the leading terms cancel.
For two runs, the combination $2\,O(2n) - O(n)$ removes $\kappa_1/n$ and leaves $-\kappa_2/(2n^2)$, which is known as Richardson extrapolation \cite{Richardson.1911}.
More runs cancel correspondingly more orders by a weighted sum $O_\infty = \sum_k \mu_k \, O(n_k)$ with $\sum_k \mu_k = 1$.
The price of the extrapolation is a larger statistical error, since the weights $\mu_k$ multiply the shot noise of each run by at most $\sum_k |\mu_k|$.\par
\revf{Unlike the $1/n$ errors, the injection error survives the extrapolation in $n$.
Within the circuit, the source probability of a spectator replica can weight each pair-rotation angle and thus compensate the drain of the source (\cref{sec:injection}).
Alternatively, the injection error can be reduced classically by a second extrapolation in $\zeta \propto 1/\eta_r$ over two or three values of $\eta_r$, applied to the $n$-extrapolated results.}
Because the residual finite-$n$ error depends on $\eta_r$, the weights of this second extrapolation amplify it as well.
The second extrapolation therefore pays off only once the injection error, which \revf{remains nearly constant in time}, clearly exceeds the extrapolated finite-$n$ error.\par
At finite $n$, the readout also distorts the conserved totals, although the circuit conserves them exactly.
\revf{Both injection layers rotate the source by angles that depend on the momentum states of the control replicas, so that tracing them out averages over slightly different source amplitudes $\psi_r(T)$.
The coherence in \cref{eq:ro_field} averages this amplitude, whereas the source probability averages its square.
Since the injection does not act on the conserved moments, they are read out as}
\begin{equation} \label{eq:ro_shrink}
    \bigl(\hat{m}_{\delta\rho},\, \hat{m}_J\bigr)^{\mathrm{meas}}(\bm{x}) \approx \bigl(\hat{m}_{\delta\rho},\, \hat{m}_J\bigr)(\bm{x})\,\Bigl(1 - \frac{\overline{\psi_r(T)^2} - \overline{\psi_r(T)}^{\,2}}{2\,\overline{\psi_r(T)}^{\,2}}\Bigr).
\end{equation}
The relative variance of the source amplitude is of order $1/n$ and the same at all nodes, so that the totals deviate in proportion to the net mass and momentum of the deviation field.
\revf{In periodic domains, these totals are known from the initial state, and a uniform shift restores them,}
\begin{equation} \label{eq:ro_conservation}
    f_i(\bm{x}) \;\longmapsto\; f_i(\bm{x}) + w_i\Bigl(\Delta\rho + \frac{\bm{c}_i\cdot\Delta\bm{j}}{c_s^2}\Bigr),
\end{equation}
where $\Delta\rho$ and $\Delta\bm{j}$ are the deficits of the total mass and momentum per node.
\revf{The shift leaves the non-conserved moments unchanged and vanishes for the standing wave of \cref{chapter:Results}, which has no net mass or momentum.}\par
\section{Numerical Results}
\label{chapter:Results}
All simulations use the D1Q3 lattice with $N = 8$ nodes, $s = 1.9$ and a standing sine wave $u(x, 0) = u_0 \sin\bigl(2\pi (x + \tfrac12)/N\bigr)$ with $u_0 = 0.05$ (Mach number $\approx 0.09$, Reynolds number $u_0 N/\nu \approx 46$), initialised at equilibrium with $\rho = 1$. 
With $\eta_f = 8$ and $\eta_r = 2.25$, the encoding has $\zeta \approx 3.6$.
\revf{Although the flow outweighs the source, the low Mach number keeps the injection angle small at $\bar{\theta}_{\mathcal{I}} \approx 0.1$ (\cref{eq:inj_scale_angle}), and with it the injection error.}
As a reference, we use the classical BGK lattice Boltzmann method with the respective equilibrium, in the compressible case with the exact $1/\rho$.
Four cases demonstrate the method:
a gate-level simulation verifies the complete circuit (\cref{fig:sim1_profiles}), two emulated runs cover the incompressible (\cref{fig:sim2_profiles}) and the compressible (\cref{fig:sim3_profiles}) equilibrium, and a long run over $50$ time steps shows the behaviour of the errors in time (\cref{fig:longrun}).\par
The complete circuit is first simulated at gate level with Qiskit Aer \cite{JavadiAbhari.2024}.
All runs use the statevector method and a history register of $b + 1 = \lceil\log_2 2\rceil + 1 = 2$ qubits per replica, with $17$, $24$ and $29$ qubits for $n = 2$, $3$ and $4$ (\cref{tab:emulator}).
Beyond $n = 4$, CPU-based circuit simulation is no longer feasible.
\begin{table}[htbp]
    \centering
    \small
    \begin{tabular}{lcccc}
        \toprule
        $n$ & steps & qubits & Qiskit Aer & deviation \\
        \midrule
        2 & 2 & 17 & statevector & $3 \cdot 10^{-16}$ \\
        3 & 2 & 24 & statevector & $4.5 \cdot 10^{-6}$ \\
        4 & 2 & 29$^{a}$ & statevector & $3.5 \cdot 10^{-6}$ \\
        \bottomrule
    \end{tabular}
    \caption{Maximum deviation of the populations between the emulator at \revf{$n_{\mathrm{ex}} = n$} and the gate-level simulation in Qiskit Aer after the two steps (D1Q3, $N = 8$). For $n = 2$, the pair rotations commute. For $n \ge 3$, the deviation stems from their ordering, which breaks the permutation symmetry.\protect\newline
    $^{a}$To fit on a standard CPU, native multi-controlled rotations of Qiskit Aer replace the AND ladders, which removes two ancillas ($31 \to 29$ qubits) without changing the operation on the replicas.}
    \label{tab:emulator}
\end{table}
We therefore evaluate $n > 4$ with a classical emulator that exploits the permutation symmetry of the replicas.
The emulator propagates the state within the symmetric bosonic subspace of the $3N + 1$ single-replica \reva{basis} states.
Following Lewin et al. \cite{Lewin.2015}, it decomposes this state into a condensate in the mean-field state $\ket{\psi}$ and excitations orthogonal to it.
\revf{At most $n_{\mathrm{ex}}$ replicas are kept outside the condensate, which truncates the $1/n$ expansion \cite{Bomann.2021}.}
This construction makes the computational cost independent of $n$.
\revf{For $n_{\mathrm{ex}} = n$, the emulator reproduces the symmetric $n$-replica dynamics exactly and applies the injection as the exponential of the summed pair generators.
The circuit instead applies the pair rotations in a fixed order, which slightly breaks the permutation symmetry and causes the symmetry-breaking error of \cref{sec:injection}.
Since the emulator works in the symmetric subspace, it cannot represent this ordered product and does not contain the symmetry-breaking error.
For $n_{\mathrm{ex}} < n$, it additionally neglects states with more than $n_{\mathrm{ex}}$ excited replicas, which form the higher orders of the $1/n$ expansion.}
\Cref{tab:emulator} compares both simulations.\par  
\begin{figure}[htb]
    \centering
    \resizebox{\textwidth}{!}{
\pgfplotsset{compat=1.18}
\colorlet{pTrue}{black}
\colorlet{pLin}{cS!30!black}
\colorlet{pInit}{cS!55!black}
\definecolor{pNa}{RGB}{158,197,242}
\definecolor{pNb}{RGB}{79,143,224}
\definecolor{pNc}{RGB}{31,79,168}
\definecolor{pRich}{RGB}{122,55,139}
\begin{tikzpicture}
\begin{groupplot}[group style={group size=2 by 2, horizontal sep=0.75cm, vertical sep=0.9cm, xlabels at=edge bottom},
  width=4.7cm, height=3.7cm, scale only axis, xmin=-0.5, xmax=7.5, xtick={0,...,7}, xlabel={$x$},
  tick label style={font=\scriptsize}, label style={font=\small}, title style={font=\small, yshift=-2pt},
  axis line style={cS!60!black}, grid=major, grid style={cS!50}, every axis plot/.append style={line width=0.6pt},
  legend style={font=\footnotesize, draw=none, fill=none, row sep=1pt}, legend columns=1, legend cell align=left]
\nextgroupplot[ylabel={$u / u_0$}, legend to name=legsim1, title={step 1}, ymin=-1.1, ymax=1.1]
\addplot[pInit, dotted] table[x=xf, y=init] {data/sim1_curve_step1.dat};
\addplot[pLin, dashed] table[x=xf, y=lin] {data/sim1_curve_step1.dat};
\addplot[pTrue, line width=0.9pt] table[x=xf, y=true] {data/sim1_curve_step1.dat};
\addplot[only marks, mark=o, mark size=2.0pt, pNa] table[x=x, y=n2] {data/sim1_points_step1.dat};
\addplot[only marks, mark=square, mark size=2.0pt, pNb] table[x=x, y=n3] {data/sim1_points_step1.dat};
\addplot[only marks, mark=triangle, mark size=2.0pt, pNc] table[x=x, y=n4] {data/sim1_points_step1.dat};
\addplot[only marks, mark=diamond, mark size=2.3pt, pRich] table[x=x, y=rich] {data/sim1_points_step1.dat};
\addplot[only marks, mark=diamond*, mark size=2.3pt, pRich] table[x=x, y=rich34] {data/sim1_points_step1.dat};
\addlegendentry{initial}\addlegendentry{linear LBM}\addlegendentry{BGK LBM}\addlegendentry{circuit $n=2$ (Aer statevector)}\addlegendentry{circuit $n=3$ (Aer statevector)}\addlegendentry{circuit $n=4$ (Aer statevector)}\addlegendentry{Richardson $n=2,3,4$}\addlegendentry{Richardson $n=3,4$}
\nextgroupplot[title={step 2}, ymin=-1.1, ymax=1.1]
\addplot[pInit, dotted] table[x=xf, y=init] {data/sim1_curve_step2.dat};
\addplot[pLin, dashed] table[x=xf, y=lin] {data/sim1_curve_step2.dat};
\addplot[pTrue, line width=0.9pt] table[x=xf, y=true] {data/sim1_curve_step2.dat};
\addplot[only marks, mark=o, mark size=2.0pt, pNa] table[x=x, y=n2] {data/sim1_points_step2.dat};
\addplot[only marks, mark=square, mark size=2.0pt, pNb] table[x=x, y=n3] {data/sim1_points_step2.dat};
\addplot[only marks, mark=triangle, mark size=2.0pt, pNc] table[x=x, y=n4] {data/sim1_points_step2.dat};
\addplot[only marks, mark=diamond, mark size=2.3pt, pRich] table[x=x, y=rich] {data/sim1_points_step2.dat};
\addplot[only marks, mark=diamond*, mark size=2.3pt, pRich] table[x=x, y=rich34] {data/sim1_points_step2.dat};
\nextgroupplot[ylabel={$(u - u_{\mathrm{lin}}) / u_0$ [\%]}]
\addplot[pLin, line width=0.4pt] coordinates {(-0.5,0) (7.5,0)};
\addplot[pTrue, line width=0.9pt] table[x=xf, y=row2] {data/sim1_curve_step1.dat};
\addplot[only marks, mark=o, mark size=2.0pt, pNa] table[x=x, y=row2_n2] {data/sim1_points_step1.dat};
\addplot[only marks, mark=square, mark size=2.0pt, pNb] table[x=x, y=row2_n3] {data/sim1_points_step1.dat};
\addplot[only marks, mark=triangle, mark size=2.0pt, pNc] table[x=x, y=row2_n4] {data/sim1_points_step1.dat};
\addplot[only marks, mark=diamond, mark size=2.3pt, pRich] table[x=x, y=row2_rich] {data/sim1_points_step1.dat};
\addplot[only marks, mark=diamond*, mark size=2.3pt, pRich] table[x=x, y=row2_rich34] {data/sim1_points_step1.dat};
\nextgroupplot[]
\addplot[pLin, line width=0.4pt] coordinates {(-0.5,0) (7.5,0)};
\addplot[pTrue, line width=0.9pt] table[x=xf, y=row2] {data/sim1_curve_step2.dat};
\addplot[only marks, mark=o, mark size=2.0pt, pNa] table[x=x, y=row2_n2] {data/sim1_points_step2.dat};
\addplot[only marks, mark=square, mark size=2.0pt, pNb] table[x=x, y=row2_n3] {data/sim1_points_step2.dat};
\addplot[only marks, mark=triangle, mark size=2.0pt, pNc] table[x=x, y=row2_n4] {data/sim1_points_step2.dat};
\addplot[only marks, mark=diamond, mark size=2.3pt, pRich] table[x=x, y=row2_rich] {data/sim1_points_step2.dat};
\addplot[only marks, mark=diamond*, mark size=2.3pt, pRich] table[x=x, y=row2_rich34] {data/sim1_points_step2.dat};
\end{groupplot}
\node[anchor=west] at ($(group c2r1.north east)!0.5!(group c2r2.south east) + (0.35cm,0)$) {\pgfplotslegendfromname{legsim1}};
\end{tikzpicture}}
    \caption{Gate-level simulation of the complete circuit for $n = 2, 3, 4$ (D1Q3, incompressible) \revf{in Qiskit Aer, for $n = 4$ with native multi-controlled rotations (\cref{tab:emulator})}. Velocity profiles $u/u_0$ after $1$ and $2$ time steps and their deviation from the linear LBM, compared with the BGK LBM and the Richardson extrapolations.}
    \label{fig:sim1_profiles}
\end{figure}
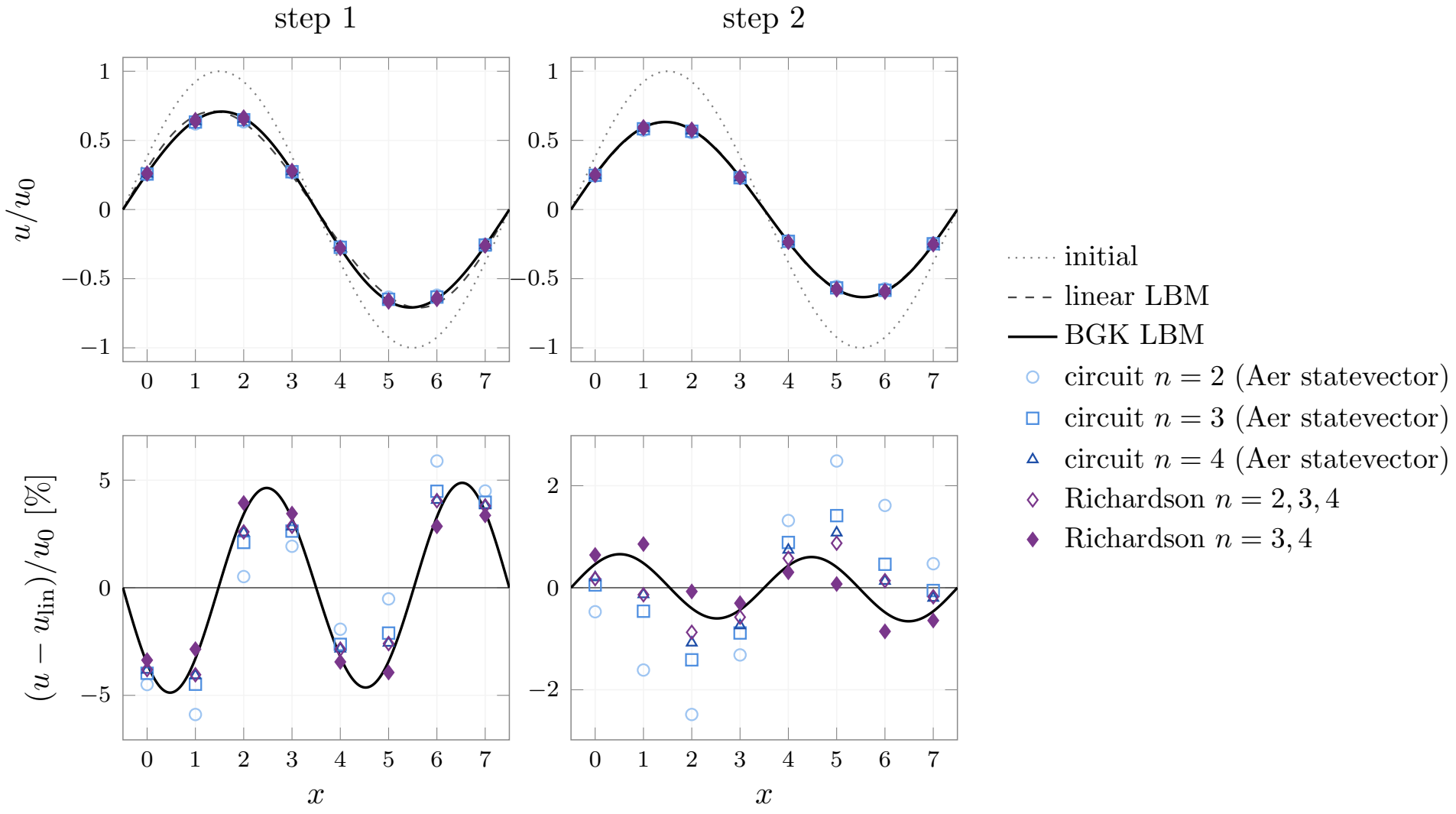
\begin{figure}[htb]
    \centering
    \resizebox{\textwidth}{!}{
\pgfplotsset{compat=1.18}
\colorlet{pTrue}{black}
\colorlet{pLin}{cS!30!black}
\colorlet{pInit}{cS!55!black}
\definecolor{pNa}{RGB}{158,197,242}
\definecolor{pNb}{RGB}{79,143,224}
\definecolor{pNc}{RGB}{31,79,168}
\definecolor{pRich}{RGB}{122,55,139}
\begin{tikzpicture}
\begin{groupplot}[group style={group size=4 by 2, horizontal sep=0.75cm, vertical sep=0.9cm, xlabels at=edge bottom},
  width=4.7cm, height=3.7cm, scale only axis, xmin=-0.5, xmax=7.5, xtick={0,...,7}, xlabel={$x$},
  tick label style={font=\scriptsize}, label style={font=\small}, title style={font=\small, yshift=-2pt},
  axis line style={cS!60!black}, grid=major, grid style={cS!50}, every axis plot/.append style={line width=0.6pt},
  legend style={font=\scriptsize, draw=none, fill=none, /tikz/every even column/.append style={column sep=0.45cm}}, legend columns=-1, legend cell align=left]
\nextgroupplot[ylabel={$u / u_0$}, legend to name=legsim2, title={step 1}, ymin=-1.1, ymax=1.1]
\addplot[pInit, dotted] table[x=xf, y=init] {data/sim2_curve_step1.dat};
\addplot[pLin, dashed] table[x=xf, y=lin] {data/sim2_curve_step1.dat};
\addplot[pTrue, line width=0.9pt] table[x=xf, y=true] {data/sim2_curve_step1.dat};
\addplot[only marks, mark=o, mark size=2.0pt, pNa] table[x=x, y=n4] {data/sim2_points_step1.dat};
\addplot[only marks, mark=square, mark size=2.0pt, pNb] table[x=x, y=n8] {data/sim2_points_step1.dat};
\addplot[only marks, mark=triangle, mark size=2.0pt, pNc] table[x=x, y=n16] {data/sim2_points_step1.dat};
\addplot[only marks, mark=diamond*, mark size=2.3pt, pRich] table[x=x, y=rich] {data/sim2_points_step1.dat};
\addlegendentry{initial}\addlegendentry{linear LBM}\addlegendentry{BGK LBM}\addlegendentry{emulator $n=4$}\addlegendentry{emulator $n=8$}\addlegendentry{emulator $n=16$}\addlegendentry{Richardson $n=4,8,16$}
\nextgroupplot[title={step 4}, ymin=-1.1, ymax=1.1]
\addplot[pInit, dotted] table[x=xf, y=init] {data/sim2_curve_step4.dat};
\addplot[pLin, dashed] table[x=xf, y=lin] {data/sim2_curve_step4.dat};
\addplot[pTrue, line width=0.9pt] table[x=xf, y=true] {data/sim2_curve_step4.dat};
\addplot[only marks, mark=o, mark size=2.0pt, pNa] table[x=x, y=n4] {data/sim2_points_step4.dat};
\addplot[only marks, mark=square, mark size=2.0pt, pNb] table[x=x, y=n8] {data/sim2_points_step4.dat};
\addplot[only marks, mark=triangle, mark size=2.0pt, pNc] table[x=x, y=n16] {data/sim2_points_step4.dat};
\addplot[only marks, mark=diamond*, mark size=2.3pt, pRich] table[x=x, y=rich] {data/sim2_points_step4.dat};
\nextgroupplot[title={step 7}, ymin=-1.1, ymax=1.1]
\addplot[pInit, dotted] table[x=xf, y=init] {data/sim2_curve_step7.dat};
\addplot[pLin, dashed] table[x=xf, y=lin] {data/sim2_curve_step7.dat};
\addplot[pTrue, line width=0.9pt] table[x=xf, y=true] {data/sim2_curve_step7.dat};
\addplot[only marks, mark=o, mark size=2.0pt, pNa] table[x=x, y=n4] {data/sim2_points_step7.dat};
\addplot[only marks, mark=square, mark size=2.0pt, pNb] table[x=x, y=n8] {data/sim2_points_step7.dat};
\addplot[only marks, mark=triangle, mark size=2.0pt, pNc] table[x=x, y=n16] {data/sim2_points_step7.dat};
\addplot[only marks, mark=diamond*, mark size=2.3pt, pRich] table[x=x, y=rich] {data/sim2_points_step7.dat};
\nextgroupplot[title={step 8}, ymin=-1.1, ymax=1.1]
\addplot[pInit, dotted] table[x=xf, y=init] {data/sim2_curve_step8.dat};
\addplot[pLin, dashed] table[x=xf, y=lin] {data/sim2_curve_step8.dat};
\addplot[pTrue, line width=0.9pt] table[x=xf, y=true] {data/sim2_curve_step8.dat};
\addplot[only marks, mark=o, mark size=2.0pt, pNa] table[x=x, y=n4] {data/sim2_points_step8.dat};
\addplot[only marks, mark=square, mark size=2.0pt, pNb] table[x=x, y=n8] {data/sim2_points_step8.dat};
\addplot[only marks, mark=triangle, mark size=2.0pt, pNc] table[x=x, y=n16] {data/sim2_points_step8.dat};
\addplot[only marks, mark=diamond*, mark size=2.3pt, pRich] table[x=x, y=rich] {data/sim2_points_step8.dat};
\nextgroupplot[ylabel={$(u - u_{\mathrm{lin}}) / u_0$ [\%]}, ymin=-7, ymax=7]
\addplot[pLin, line width=0.4pt] coordinates {(-0.5,0) (7.5,0)};
\addplot[pTrue, line width=0.9pt] table[x=xf, y=row2] {data/sim2_curve_step1.dat};
\addplot[only marks, mark=o, mark size=2.0pt, pNa] table[x=x, y=row2_n4] {data/sim2_points_step1.dat};
\addplot[only marks, mark=square, mark size=2.0pt, pNb] table[x=x, y=row2_n8] {data/sim2_points_step1.dat};
\addplot[only marks, mark=triangle, mark size=2.0pt, pNc] table[x=x, y=row2_n16] {data/sim2_points_step1.dat};
\addplot[only marks, mark=diamond*, mark size=2.3pt, pRich] table[x=x, y=row2_rich] {data/sim2_points_step1.dat};
\nextgroupplot[ymin=-7, ymax=7]
\addplot[pLin, line width=0.4pt] coordinates {(-0.5,0) (7.5,0)};
\addplot[pTrue, line width=0.9pt] table[x=xf, y=row2] {data/sim2_curve_step4.dat};
\addplot[only marks, mark=o, mark size=2.0pt, pNa] table[x=x, y=row2_n4] {data/sim2_points_step4.dat};
\addplot[only marks, mark=square, mark size=2.0pt, pNb] table[x=x, y=row2_n8] {data/sim2_points_step4.dat};
\addplot[only marks, mark=triangle, mark size=2.0pt, pNc] table[x=x, y=row2_n16] {data/sim2_points_step4.dat};
\addplot[only marks, mark=diamond*, mark size=2.3pt, pRich] table[x=x, y=row2_rich] {data/sim2_points_step4.dat};
\nextgroupplot[ymin=-7, ymax=7]
\addplot[pLin, line width=0.4pt] coordinates {(-0.5,0) (7.5,0)};
\addplot[pTrue, line width=0.9pt] table[x=xf, y=row2] {data/sim2_curve_step7.dat};
\addplot[only marks, mark=o, mark size=2.0pt, pNa] table[x=x, y=row2_n4] {data/sim2_points_step7.dat};
\addplot[only marks, mark=square, mark size=2.0pt, pNb] table[x=x, y=row2_n8] {data/sim2_points_step7.dat};
\addplot[only marks, mark=triangle, mark size=2.0pt, pNc] table[x=x, y=row2_n16] {data/sim2_points_step7.dat};
\addplot[only marks, mark=diamond*, mark size=2.3pt, pRich] table[x=x, y=row2_rich] {data/sim2_points_step7.dat};
\nextgroupplot[ymin=-7, ymax=7]
\addplot[pLin, line width=0.4pt] coordinates {(-0.5,0) (7.5,0)};
\addplot[pTrue, line width=0.9pt] table[x=xf, y=row2] {data/sim2_curve_step8.dat};
\addplot[only marks, mark=o, mark size=2.0pt, pNa] table[x=x, y=row2_n4] {data/sim2_points_step8.dat};
\addplot[only marks, mark=square, mark size=2.0pt, pNb] table[x=x, y=row2_n8] {data/sim2_points_step8.dat};
\addplot[only marks, mark=triangle, mark size=2.0pt, pNc] table[x=x, y=row2_n16] {data/sim2_points_step8.dat};
\addplot[only marks, mark=diamond*, mark size=2.3pt, pRich] table[x=x, y=row2_rich] {data/sim2_points_step8.dat};
\end{groupplot}
\node[anchor=north] at ($(group c1r2.south west)!0.5!(group c4r2.south east) + (0,-0.85cm)$) {\pgfplotslegendfromname{legsim2}};
\end{tikzpicture}}
    \caption{Emulated circuit for $n = 4, 8, 16$ at \revf{$n_{\mathrm{ex}} = 3$} (D1Q3, incompressible). Velocity profiles $u/u_0$ after $1$, $4$, $7$ and $8$ time steps and their deviation from the linear LBM, which isolates the quadratic equilibrium, compared with the BGK LBM and the Richardson extrapolation.}
    \label{fig:sim2_profiles}
\end{figure}
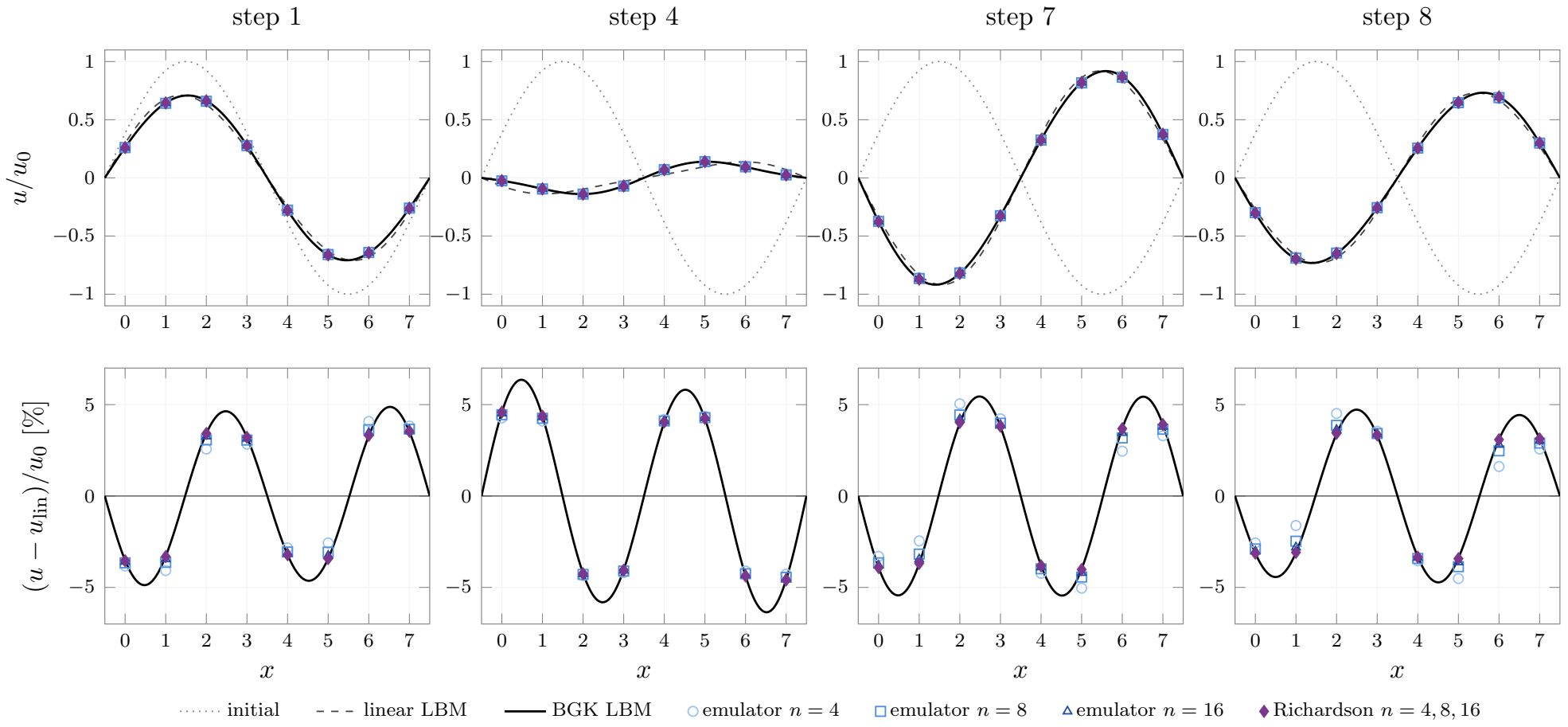
\begin{figure}[htb]
    \centering
    \resizebox{\textwidth}{!}{
\pgfplotsset{compat=1.18}
\colorlet{pTrue}{black}
\colorlet{pLin}{cS!30!black}
\colorlet{pInit}{cS!55!black}
\definecolor{pNa}{RGB}{158,197,242}
\definecolor{pNb}{RGB}{79,143,224}
\definecolor{pNc}{RGB}{31,79,168}
\definecolor{pRich}{RGB}{122,55,139}
\begin{tikzpicture}
\begin{groupplot}[group style={group size=4 by 2, horizontal sep=0.75cm, vertical sep=0.9cm, xlabels at=edge bottom},
  width=4.7cm, height=3.7cm, scale only axis, xmin=-0.5, xmax=7.5, xtick={0,...,7}, xlabel={$x$},
  tick label style={font=\scriptsize}, label style={font=\small}, title style={font=\small, yshift=-2pt},
  axis line style={cS!60!black}, grid=major, grid style={cS!50}, every axis plot/.append style={line width=0.6pt},
  legend style={font=\scriptsize, draw=none, fill=none, /tikz/every even column/.append style={column sep=0.45cm}}, legend columns=-1, legend cell align=left]
\nextgroupplot[ylabel={$u / u_0$}, legend to name=legsim3, title={step 1}, ymin=-1.1, ymax=1.1]
\addplot[pInit, dotted] table[x=xf, y=init] {data/sim3_curve_step1.dat};
\addplot[pLin, dashed] table[x=xf, y=lin] {data/sim3_curve_step1.dat};
\addplot[pTrue, line width=0.9pt] table[x=xf, y=true] {data/sim3_curve_step1.dat};
\addplot[only marks, mark=o, mark size=2.0pt, pNa] table[x=x, y=n4] {data/sim3_points_step1.dat};
\addplot[only marks, mark=square, mark size=2.0pt, pNb] table[x=x, y=n8] {data/sim3_points_step1.dat};
\addplot[only marks, mark=triangle, mark size=2.0pt, pNc] table[x=x, y=n16] {data/sim3_points_step1.dat};
\addplot[only marks, mark=diamond*, mark size=2.3pt, pRich] table[x=x, y=rich] {data/sim3_points_step1.dat};
\addlegendentry{initial}\addlegendentry{linear LBM}\addlegendentry{BGK LBM}\addlegendentry{emulator $n=4$}\addlegendentry{emulator $n=8$}\addlegendentry{emulator $n=16$}\addlegendentry{Richardson $n=4,8,16$}
\nextgroupplot[title={step 4}, ymin=-1.1, ymax=1.1]
\addplot[pInit, dotted] table[x=xf, y=init] {data/sim3_curve_step4.dat};
\addplot[pLin, dashed] table[x=xf, y=lin] {data/sim3_curve_step4.dat};
\addplot[pTrue, line width=0.9pt] table[x=xf, y=true] {data/sim3_curve_step4.dat};
\addplot[only marks, mark=o, mark size=2.0pt, pNa] table[x=x, y=n4] {data/sim3_points_step4.dat};
\addplot[only marks, mark=square, mark size=2.0pt, pNb] table[x=x, y=n8] {data/sim3_points_step4.dat};
\addplot[only marks, mark=triangle, mark size=2.0pt, pNc] table[x=x, y=n16] {data/sim3_points_step4.dat};
\addplot[only marks, mark=diamond*, mark size=2.3pt, pRich] table[x=x, y=rich] {data/sim3_points_step4.dat};
\nextgroupplot[title={step 7}, ymin=-1.1, ymax=1.1]
\addplot[pInit, dotted] table[x=xf, y=init] {data/sim3_curve_step7.dat};
\addplot[pLin, dashed] table[x=xf, y=lin] {data/sim3_curve_step7.dat};
\addplot[pTrue, line width=0.9pt] table[x=xf, y=true] {data/sim3_curve_step7.dat};
\addplot[only marks, mark=o, mark size=2.0pt, pNa] table[x=x, y=n4] {data/sim3_points_step7.dat};
\addplot[only marks, mark=square, mark size=2.0pt, pNb] table[x=x, y=n8] {data/sim3_points_step7.dat};
\addplot[only marks, mark=triangle, mark size=2.0pt, pNc] table[x=x, y=n16] {data/sim3_points_step7.dat};
\addplot[only marks, mark=diamond*, mark size=2.3pt, pRich] table[x=x, y=rich] {data/sim3_points_step7.dat};
\nextgroupplot[title={step 8}, ymin=-1.1, ymax=1.1]
\addplot[pInit, dotted] table[x=xf, y=init] {data/sim3_curve_step8.dat};
\addplot[pLin, dashed] table[x=xf, y=lin] {data/sim3_curve_step8.dat};
\addplot[pTrue, line width=0.9pt] table[x=xf, y=true] {data/sim3_curve_step8.dat};
\addplot[only marks, mark=o, mark size=2.0pt, pNa] table[x=x, y=n4] {data/sim3_points_step8.dat};
\addplot[only marks, mark=square, mark size=2.0pt, pNb] table[x=x, y=n8] {data/sim3_points_step8.dat};
\addplot[only marks, mark=triangle, mark size=2.0pt, pNc] table[x=x, y=n16] {data/sim3_points_step8.dat};
\addplot[only marks, mark=diamond*, mark size=2.3pt, pRich] table[x=x, y=rich] {data/sim3_points_step8.dat};
\nextgroupplot[ylabel={$(u_{\mathrm{c}} - u_{\mathrm{i}}) / u_0$ [\%]}, ymin=-0.07, ymax=0.07]
\addplot[pLin, line width=0.4pt] coordinates {(-0.5,0) (7.5,0)};
\addplot[pTrue, line width=0.9pt] table[x=xf, y=row2] {data/sim3_curve_step1.dat};
\addplot[only marks, mark=o, mark size=2.0pt, pNa] table[x=x, y=row2_n4] {data/sim3_points_step1.dat};
\addplot[only marks, mark=square, mark size=2.0pt, pNb] table[x=x, y=row2_n8] {data/sim3_points_step1.dat};
\addplot[only marks, mark=triangle, mark size=2.0pt, pNc] table[x=x, y=row2_n16] {data/sim3_points_step1.dat};
\addplot[only marks, mark=diamond*, mark size=2.3pt, pRich] table[x=x, y=row2_rich] {data/sim3_points_step1.dat};
\nextgroupplot[ymin=-0.07, ymax=0.07]
\addplot[pLin, line width=0.4pt] coordinates {(-0.5,0) (7.5,0)};
\addplot[pTrue, line width=0.9pt] table[x=xf, y=row2] {data/sim3_curve_step4.dat};
\addplot[only marks, mark=o, mark size=2.0pt, pNa] table[x=x, y=row2_n4] {data/sim3_points_step4.dat};
\addplot[only marks, mark=square, mark size=2.0pt, pNb] table[x=x, y=row2_n8] {data/sim3_points_step4.dat};
\addplot[only marks, mark=triangle, mark size=2.0pt, pNc] table[x=x, y=row2_n16] {data/sim3_points_step4.dat};
\addplot[only marks, mark=diamond*, mark size=2.3pt, pRich] table[x=x, y=row2_rich] {data/sim3_points_step4.dat};
\nextgroupplot[ymin=-0.07, ymax=0.07]
\addplot[pLin, line width=0.4pt] coordinates {(-0.5,0) (7.5,0)};
\addplot[pTrue, line width=0.9pt] table[x=xf, y=row2] {data/sim3_curve_step7.dat};
\addplot[only marks, mark=o, mark size=2.0pt, pNa] table[x=x, y=row2_n4] {data/sim3_points_step7.dat};
\addplot[only marks, mark=square, mark size=2.0pt, pNb] table[x=x, y=row2_n8] {data/sim3_points_step7.dat};
\addplot[only marks, mark=triangle, mark size=2.0pt, pNc] table[x=x, y=row2_n16] {data/sim3_points_step7.dat};
\addplot[only marks, mark=diamond*, mark size=2.3pt, pRich] table[x=x, y=row2_rich] {data/sim3_points_step7.dat};
\nextgroupplot[ymin=-0.07, ymax=0.07]
\addplot[pLin, line width=0.4pt] coordinates {(-0.5,0) (7.5,0)};
\addplot[pTrue, line width=0.9pt] table[x=xf, y=row2] {data/sim3_curve_step8.dat};
\addplot[only marks, mark=o, mark size=2.0pt, pNa] table[x=x, y=row2_n4] {data/sim3_points_step8.dat};
\addplot[only marks, mark=square, mark size=2.0pt, pNb] table[x=x, y=row2_n8] {data/sim3_points_step8.dat};
\addplot[only marks, mark=triangle, mark size=2.0pt, pNc] table[x=x, y=row2_n16] {data/sim3_points_step8.dat};
\addplot[only marks, mark=diamond*, mark size=2.3pt, pRich] table[x=x, y=row2_rich] {data/sim3_points_step8.dat};
\end{groupplot}
\node[anchor=north] at ($(group c1r2.south west)!0.5!(group c4r2.south east) + (0,-0.85cm)$) {\pgfplotslegendfromname{legsim3}};
\end{tikzpicture}}
    \caption{Emulated circuit with the compressible equilibrium, $1/\rho \approx 2 - \rho$, as in \cref{fig:sim2_profiles}. Velocity profiles $u_{\mathrm{c}}/u_0$ and their difference $(u_{\mathrm{c}} - u_{\mathrm{i}})/u_0$ to the incompressible velocity $u_{\mathrm{i}}$ at equal $n$, which isolates the cubic contribution.}
    \label{fig:sim3_profiles}
\end{figure}
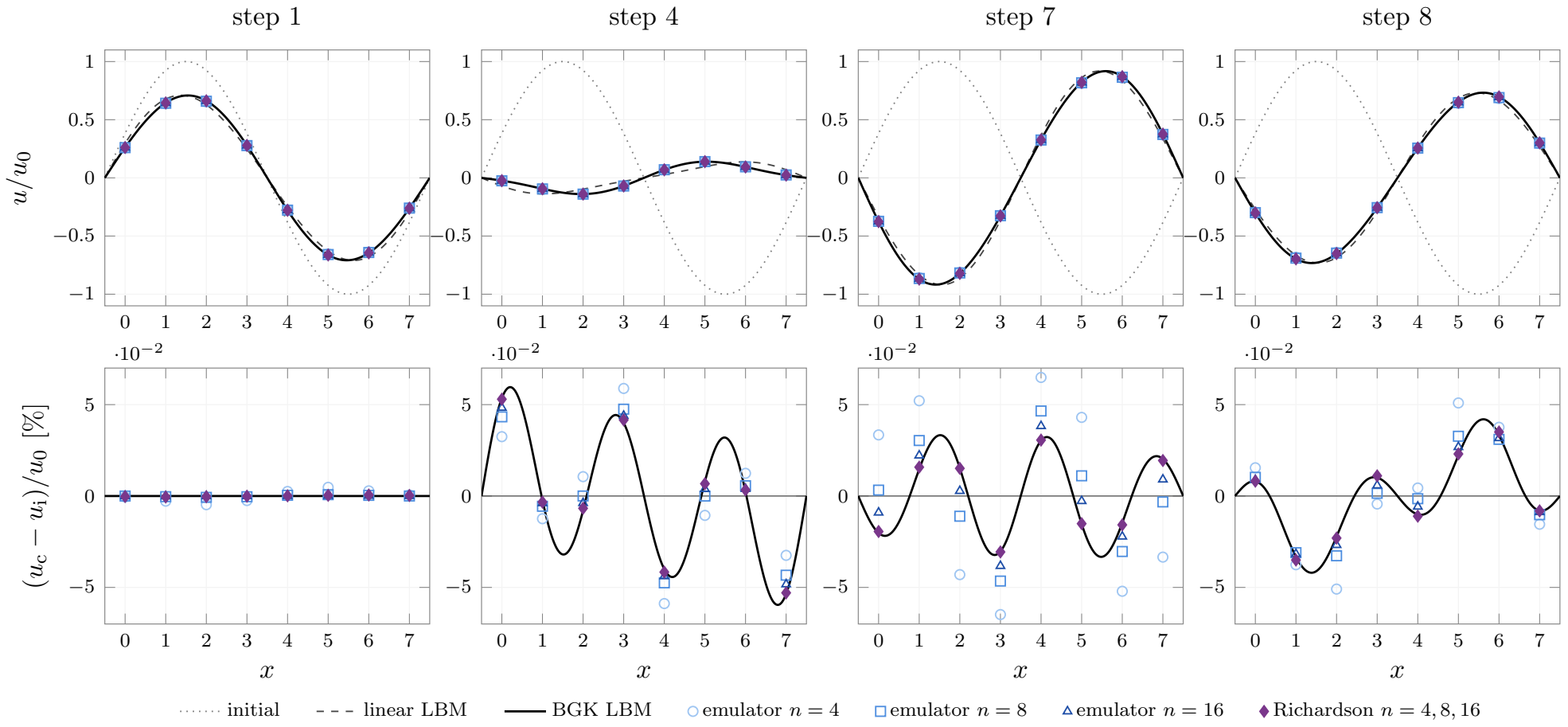
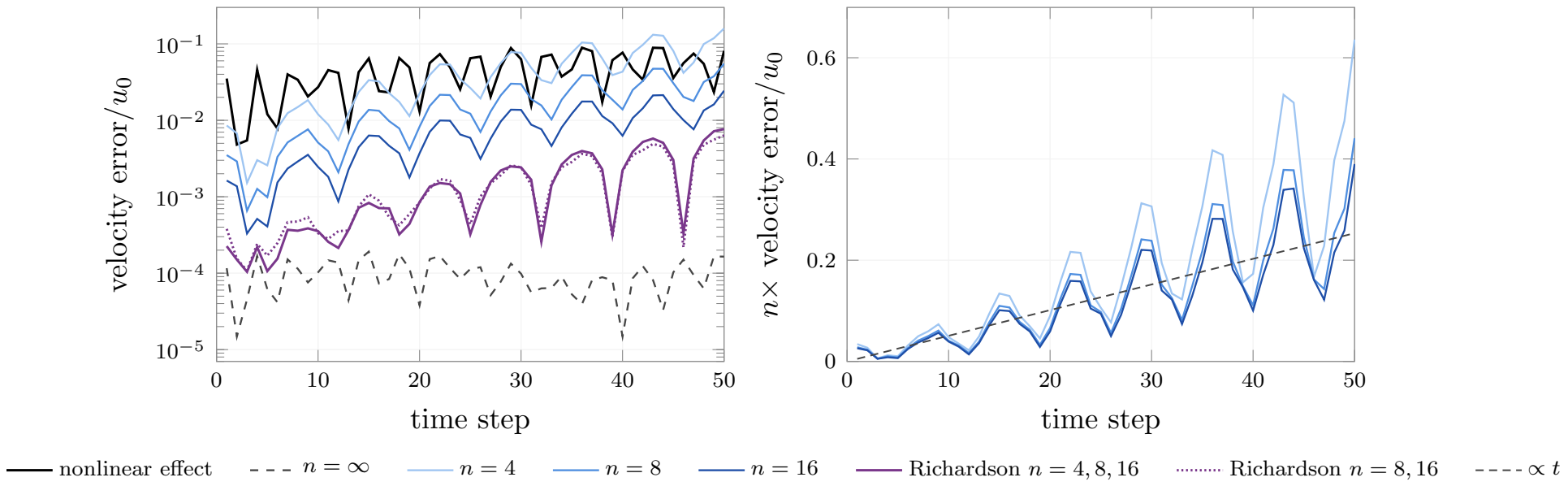
\begin{figure}[htb]
    \centering
    \resizebox{\textwidth}{!}{
\pgfplotsset{compat=1.18}
\colorlet{pTrue}{black}
\colorlet{pLin}{cS!30!black}
\definecolor{pNa}{RGB}{158,197,242}
\definecolor{pNb}{RGB}{79,143,224}
\definecolor{pNc}{RGB}{31,79,168}
\definecolor{pRich}{RGB}{122,55,139}
\begin{tikzpicture}
\begin{groupplot}[group style={group size=2 by 1, horizontal sep=1.6cm},
  width=6.6cm, height=4.6cm, scale only axis, xmin=0, xmax=50, xlabel={time step},
  tick label style={font=\scriptsize}, label style={font=\small},
  axis line style={cS!60!black}, grid=major, grid style={cS!50}, every axis plot/.append style={line width=0.7pt},
  legend style={font=\scriptsize, draw=none, fill=none, /tikz/every even column/.append style={column sep=0.4cm}},
  legend columns=-1, legend cell align=left]
\nextgroupplot[ymode=log, ymin=7e-06, ymax=0.3, ylabel={velocity error$/u_0$}, legend to name=leglongrun]
\addplot[pTrue, line width=0.9pt] table[x=t, y=nonlin] {data/longrun_T50.dat};
\addplot[pLin, dashed] table[x=t, y=inj] {data/longrun_T50.dat};
\addplot[pNa] table[x=t, y=n4] {data/longrun_T50.dat};
\addplot[pNb] table[x=t, y=n8] {data/longrun_T50.dat};
\addplot[pNc] table[x=t, y=n16] {data/longrun_T50.dat};
\addplot[pRich, line width=0.9pt] table[x=t, y=rich3] {data/longrun_T50.dat};
\addplot[pRich, densely dotted, line width=0.9pt] table[x=t, y=rich2] {data/longrun_T50.dat};
\addlegendentry{nonlinear effect}\addlegendentry{$n=\infty$}\addlegendentry{$n=4$}\addlegendentry{$n=8$}\addlegendentry{$n=16$}\addlegendentry{Richardson $n=4,8,16$}\addlegendentry{Richardson $n=8,16$}
\addlegendimage{pLin, densely dashed, line width=0.6pt}\addlegendentry{$\propto t$}
\nextgroupplot[ymin=0, ylabel={$n \times$ velocity error$/u_0$}]
\addplot[pNa] table[x=t, y=s4] {data/longrun_T50.dat};
\addplot[pNb] table[x=t, y=s8] {data/longrun_T50.dat};
\addplot[pNc] table[x=t, y=s16] {data/longrun_T50.dat};
\addplot[pLin, densely dashed, line width=0.6pt] table[x=t, y=guide] {data/longrun_T50.dat};
\end{groupplot}
\node[anchor=north] at ($(group c1r1.south west)!0.5!(group c2r1.south east) + (0,-1.0cm)$) {\pgfplotslegendfromname{leglongrun}};
\end{tikzpicture}}
    \caption{Emulated circuit for $n = 4, 8, 16$ at \revf{$n_{\mathrm{ex}} = 3$} over $50$ time steps (D1Q3, incompressible). Maximum velocity deviation $\max_{\bm{x}} \lvert u - u_{\mathrm{LBM}} \rvert$ from the BGK LBM over all nodes, normalised by $u_0$, and the same error scaled by $n$.}
    \label{fig:longrun}
\end{figure}
Even at gate level, with only $n = 2$ to $4$ replicas, the circuit reproduces the nonlinear behaviour of the reference (\cref{fig:sim1_profiles}).
Whereas the initial wave consists of a single mode, the deviation of the BGK from the linear LBM has twice its wavenumber, the second harmonic generated by the quadratic term $u^2$ in the equilibrium.
Although the quadratic term is never evaluated explicitly and instead emerges from the partner replicas' control probabilities, the results reproduce this harmonic in both shape and sign, up to a finite-$n$ offset.
As $n$ increases, the results move monotonically towards the BGK solution, as expected from the mean-field closure of \cref{sec:mean_field}.\par
In the emulated runs, this trend continues up to $n = 16$ while the standing wave oscillates and decays over eight steps (\cref{fig:sim2_profiles}).
The finite-$n$ deviation from the reference is largest where the nonlinear contribution peaks, since the injection acts most strongly there.
It grows from step to step as the replica correlations accumulate.
\revf{The Richardson extrapolation reduces the deviation of the $n = 16$ run from the BGK solution by a factor of two to nine.}
With the compressible equilibrium, the velocity profiles remain visually indistinguishable from the incompressible ones (\cref{fig:sim3_profiles}).
Only their difference reveals the compressible contribution, which vanishes at the first step, since the initial density is uniform, and appears once the sound wave has built up density deviations.\par
Over $50$ time steps, the long run exposes how the finite-$n$ error evolves (\cref{fig:longrun}).
Every error curve oscillates with the acoustic half-period of about seven steps because the error is carried by the same wave and alternates between velocity and density.
Beneath this oscillation, the error envelope grows by more than an order of magnitude, whereas the nonlinear effect grows only slowly.
\revf{On the logarithmic scale, the curves for different $n$ are shifted copies of each other.
Scaled by $n$, those for $n = 8$ and $16$ collapse approximately onto a single curve at all times, which confirms the $1/n$ expansion throughout the run.}
Only $n = 4$ departs from this collapse at late times, since the higher orders of the $1/n$ expansion are no longer negligible for so few replicas.
Consequently, a single run with few replicas gradually loses the nonlinear signal, while \revf{the extrapolated error remains clearly below it}.
The limit $n \to \infty$ is computed directly with the mean-field map of \cref{sec:mean_field}, which propagates a single replica and evaluates the injection from its own state.
In this limit, the finite-$n$ error vanishes, so the dashed curve shows the injection error alone, which remains nearly constant, since the \revf{conjugated injection} keeps the source close to its initial value.
Since the finite-$n$ error limits the accuracy and grows with the integration time, longer runs require more replicas.

\section{Conclusion and Outlook}
\label{chapter:Conclusion}
This work presents a quantum algorithm for the lattice Boltzmann method that includes the full nonlinear collision.
The key challenge is the mismatch between the linear evolution of a quantum state and the quadratic equilibrium of the collision.
We resolve this challenge with the mean-field embedding of Lloyd et al.~\cite{Lloyd.2020}, in which $n$ replicas of the lattice state evolve linearly, and the nonlinearity emerges from their interaction.
In contrast to Carleman linearisation, no hierarchy of tensor powers needs to be truncated. \par
Each time step follows the classical sequence of collision and streaming.
The populations are encoded as deviations from the rest state, and an unused velocity basis state holds the source that feeds the equilibrium.
Owing to the $1/\sqrt{w_i}$ weighting, the Hermite moment transform becomes a unitary gate on the velocity qubits.
The relaxation is realised as a unitary dilation \revf{that marks the dissipated amplitude in a history register}, and \revf{it succeeds in every run, without postselection}.
The equilibrium injection is the core of the algorithm.
It rotates amplitude between the source of one replica and its stress, controlled by the momentum state of a partner replica.
The quadratic equilibrium therefore never needs to be evaluated, but instead arises from the control probability.
\revf{Split into two layers around the relaxation, the injection exposes only the non-equilibrium stress to the relaxation and thereby reduces the drain of the source.}
The same construction yields the cubic term of the compressible equilibrium through three-replica couplings.
The streaming completes the step as a diagonal phase in Fourier space.
After the last step, the signed field is recovered from the off-diagonal elements, and Richardson extrapolation in $n$ removes much of the finite-$n$ error.\par
For proof of principle, gate-level simulations with up to $29$ qubits and an emulator with up to $16$ replicas confirm functionality on the D1Q3 benchmark.
For both incompressible and compressible equilibrium, the replicas reproduce the nonlinear contribution of the reference and approach it as $n$ increases.
The simulations thus show that the nonlinear collision is realised within linear evolution of the replicas, without extracting information from the quantum state between time steps.
Since every block acts on all $N$ nodes in superposition, each replica requires only $\log_2 N$ position qubits, and apart from state preparation and final readout, the cost per time step grows only polylogarithmically with the grid size. \par
The prefactor of this scaling is set by the number of replicas.
Since the finite-$n$ error grows approximately linearly with time (\cref{fig:longrun}), $n$ must grow proportionally to the number of time steps $T$.
The gate count per run \reva{is then $\mathcal{O}(n^2 T\log N)$, and $\mathcal{O}(n^3 T\log N)$} with the three-replica couplings of the compressible equilibrium.
Long integration times on large lattices thus call for strategies that reduce the number of replicas required, such as higher-order extrapolation in $n$.\par
The extension to D2Q9, D3Q27 and the MRT model follows directly from the constructions of \cref{chap:algorithm}, which add moments and relaxation angles.
Together with wall boundary conditions, which are not yet included, this paves the way for two- and three-dimensional benchmark flows.
The multi-controlled gates of the injection and the quadratic number of pair rotations place the algorithm in the fault-tolerant regime rather than on current noisy hardware.
The present construction, however, shows that the collision nonlinearity is not a fundamental barrier to a quantum lattice Boltzmann method.
\section*{CRediT authorship contribution statement}
\textbf{Lukas C. Birk}: Writing -- Original Draft, Visualisation, Software, Methodology, Formal analysis, Conceptualisation.
\textbf{Josef M. Winter}: Writing -- Review \& Editing, Supervision, Software, Formal analysis, Conceptualisation. 
\textbf{Felix Tennie}: Writing -- Review \& Editing, Supervision, Conceptualisation. 
\textbf{Daniel Berger}: Writing -- Review \& Editing, Supervision, Funding acquisition. 
\textbf{Nikolaus A. Adams}: Writing -- Review \& Editing, Supervision, Project administration, Funding acquisition, Conceptualisation.

\section*{Declaration of competing interest}
The authors declare that they have no known competing financial
interests or personal relationships that could have appeared to influence
the work reported in this paper.

\section*{Data availability}
The data supporting the findings of this study, together with the algorithms required to reproduce the results, will be made publicly available upon publication of the manuscript.

\section*{Declaration of generative AI and AI-assisted technologies in the writing process}
Claude was used as a coding assistant to accelerate the implementation, clean up the code and improve its performance.
During the preparation of this work, the authors used Grammarly and Claude to improve readability.
After using these tools, the authors reviewed and edited the content as needed and take full responsibility for the content of the publication.

\section*{Acknowledgements}
The authors gratefully acknowledge funding for this research from Siemens Digital Industries Software.

\bibliographystyle{elsarticle-num} 
\bibliography{literature.bib}

\end{document}